\documentclass[aps, prd, twocolumn,tightenlines, notitlepage, superscriptaddress, nofootinbib, preprintnumbers, floatfix,showkeys,10pt,altaffilletter]{revtex4-2}

\usepackage{afterpage}

\usepackage{upgreek}
\usepackage{placeins}

\usepackage[official]{eurosym}
\usepackage[normalem]{ulem}
\usepackage{amstext}
\usepackage{graphicx}
\graphicspath{{plots/}}
\usepackage{url}
\usepackage{color}
\usepackage{ulem}
\usepackage[version=4]{mhchem}
\usepackage[utf8]{inputenc}
\usepackage{fontawesome}
\usepackage{yfonts}
\usepackage{amsmath}
\usepackage{xspace}
\usepackage{soul}

\pdfoutput=1
\usepackage{textcomp}
\usepackage{comment}
\usepackage{yfonts}
\usepackage{epsfig,amsfonts,mathrsfs,graphicx,color,slashed,multirow}
\usepackage{latexsym,graphicx,slashed,color,enumerate,url,cancel,gensymb}
\usepackage{textcomp}

\usepackage{slashed}
\usepackage{aas_macros}

\usepackage[dvipsnames]{xcolor}
\usepackage[colorlinks,pdfstartview=FitV,breaklinks=true]{hyperref}
\usepackage{booktabs}
\usepackage{adjustbox}
\usepackage{textgreek} 
\usepackage{caption, subcaption} 
\usepackage{ragged2e} 
\DeclareCaptionJustification{justified}{\justifying}

\usepackage{booktabs} 
\usepackage{float}
\usepackage{orcidlink}
\usepackage{lmodern}
\usepackage{ae,aecompl}
\usepackage{appendix}
\usepackage{accents}

\usepackage{tikz}

\usepackage[capitalise]{cleveref}

\newcommand{\NbodyIMRI}{\textsc{NbodyIMRI}\xspace}
\newcommand{\HaloFeedback}{\textsc{HaloFeedback}\xspace}

\setstcolor{Cerulean}

\definecolor{mediumpersianblue}{rgb}{0.0, 0.4, 0.65}

\AtBeginDocument{\hypersetup{citecolor=mediumpersianblue,linkcolor=mediumpersianblue,urlcolor=mediumpersianblue}}
\usepackage{appendix}

\begin{document}

\newcommand{\diff}{\ensuremath{\mathrm{d}}}

\newcommand{\Ledd}{\ensuremath{L_\mathrm{Edd}}}
\newcommand{\Msun}{\ensuremath{M_\odot}}
\newcommand{\Mdot}{\ensuremath{\dot{M}}}
\newcommand{\MPBH}
{\ensuremath{M_\mathrm{PBH}}}
\newcommand{\MBH}
{\ensuremath{M_\mathrm{BH}}}
\newcommand{\MH}
{\ensuremath{M_\mathrm{h}}}
\newcommand{\fPBH}
{\ensuremath{f_\mathrm{PBH}}}

\newcommand{\GeV}
{\ensuremath{\mathrm{GeV}}}
\newcommand{\cm}
{\ensuremath{\mathrm{cm}}}
\newcommand{\gr}
{\ensuremath{\mathrm{g}}}
\newcommand{\pc}
{\ensuremath{\mathrm{pc}}}
\newcommand{\Rsun}
{\ensuremath{R_\odot}}

\newcommand{\rsp}
{\ensuremath{r_\mathrm{sp}}}
\newcommand{\rhosp}
{\ensuremath{\rho_\mathrm{sp}}}
\newcommand{\rhoDM}
{\ensuremath{\rho_\mathrm{DM}}}
\newcommand{\rhob}
{\ensuremath{\rho_\mathrm{bkg}}}
\newcommand{\rhoSun}
{\ensuremath{\rho_\odot}}

\newcommand{\Edot}{\dot E}                 
\newcommand{\Edotz}{\dot E_0}             
\newcommand{\Torb}{T_{\rm orb}}
\newcommand{\Norb}{N_{\rm orb}} 
\newcommand{\rorb}{r_{\rm orb}}  
\newcommand{\lnL}{\ln\Lambda}

\newcommand{\MDM}
{\ensuremath{M_\mathrm{DM}}}

\newcommand{\vrel}{v_\mathrm{rel}}
\newcommand{\vrelhatvec}{\hat{\mathbf{v}}_\mathrm{rel}}
\newcommand{\vrelvec}{\ensuremath{\mathbf{v}_\mathrm{rel}}}

\newcommand{\vorb}{v_\mathrm{orb}}
\newcommand{\vorbvec}{\ensuremath{\mathbf{v}_\mathrm{orb}}}
\newcommand{\vorbhatvec}{\hat{\mathbf{v}}_\mathrm{orb}}

\newcommand{\epara}{\hat{\mathbf{e}}_\parallel}
\newcommand{\eperp}{\hat{\mathbf{e}}_\perp}

\newcommand{\bn}
{\ensuremath{b_{90}}}

\newcommand{\CDFhat}
{\hat{\mathcal{C}}_\mathrm{DF} }

%%%%%%%%%%%%%%%%%%%%%%%%%%%%%%%%%%%%%%%%%%%%%%%%%%%%%%%%%%%%%%%%%%%%%%%%%%%%%%%%%%%%%%%

\preprint{}

\title{How fast does an orbiting companion erode a dark matter spike? \\Depletion timescales and dynamical friction from $N$-body simulations} %placeholder title

\author{Francesca Scarcella}
\email{scarcella@ifca.es}
\author{Bradley J. Kavanagh}
\email{kavanagh@ifca.es}

\affiliation{\IFCA}

\newcommand{\IFCA}{Instituto de F\'isica de Cantabria (IFCA, UC-CSIC), Av.~de
Los Castros s/n, 39005 Santander, Spain}

\keywords{}
%%%%%%%%%%%%%%%%%%%%%%%%%%%%%%%%%%%%%%%%%%%%%%%%%%%%%%%%%%%%%%%%%%%%%%%%%%%%%%%%%%%%%%%%%%%%%
\begin{abstract} 

Dark matter (DM) around black holes can imprint promising environmental signatures in gravitational-wave (GW) signals. However, orbiting compact objects inject energy into this DM `spike' and deplete it substantially. In this work, we use Newtonian $N$-body simulations to measure the characteristic timescale for this depletion, for mass ratios $q = m_2/m_1 = 10^{-3}$-- $0.7$. In units of the orbital period, we find that the depletion timescale is independent of the local density and of the total mass, and it scales as $q^{-2}$ for small $q$. We derive a simple analytical model with no fitted parameters, relating this timescale to the phase-space distribution of dark matter particles, which matches the measurements at the $\sim 10 \%$ level. We also find that, at fixed orbital radius, dynamical friction decays first exponentially and then as a power law, following a single curve across all $q$, for which we give scalable expressions.
These results apply to a wide range of open problems, such as the long-term survival of DM spikes, their imprint on GW signals, and the anomalous period decay in low-mass X-ray binaries. Finally, we show that, as depletion progresses, the friction no longer tracks the local density, highlighting the need for a full phase-space treatment of the friction and of the spike response. 

\end{abstract}

\maketitle

\section{Introduction}

The nature of Dark Matter (DM) remains one of the largest mysteries in the fields of cosmology, astrophysics and particle physics~\cite{Bertone:2004pz,Bertone:2018krk}. But while DM makes up 84\% of the matter content of the Universe~\cite{Planck:2018vyg}, a diverse global search program has yet to detect it beyond its gravitational influence~\cite{Bozorgnia:2024pwk}. In recent years, extreme astrophysical environments have received increasing attention as novel and promising probes of DM~\cite{Baryakhtar:2022hbu,Herrera:2026wcj}. In particular, Black Holes (BHs) are expected to form large overdensities of DM around them in certain scenarios~\cite{Gondolo:1999ef,Ullio:2001fb,Zhao:2005zr,Mack:2006gz}. If they can be detected and their properties measured, these `spikes' could tell us about the nature of DM~\cite{Hannuksela:2019vip,Cole:2022yzw}, as well as provide hints about the formation and evolution of the BHs which host them~\cite{Coogan:2021uqv,Cole:2022ucw,Bertone:2024wbn,Caiozzo:2025mye,Tolino:2026zth}. Luckily, DM spikes give rise to a universal signature in compact object binaries: they affect the rate of inspiral through dynamical friction~\cite{Chandrasekhar:1943I,Chandrasekhar:1943II,Chandrasekhar:1943III}, with smaller effects also arising through accretion and the additional enclosed mass~\cite{Macedo:2013qea,Barausse:2014tra,Barausse:2014pra,Cardoso:2019rou}.

The impact of DM spikes on the evolution of intermediate- and extreme-mass-ratio inspirals (IMRIs and EMRIs), and on the resulting gravitational wave (GW) signals, has been discussed extensively in the literature~(see e.g.~\cite{Eda:2013gg,Eda:2014kra,Kavanagh:2020cfn,Yue:2017iwc,Yue:2018vtk,Yue_2019,Edwards:2019tzf,Becker:2021ivq,Dai:2021olt,Speeney:2022ryg,Mukherjee:2023lzn,Dosopoulou:2023umg,Montalvo:2024iwq,Zhang:2024ugv,Karydas:2024fcn,Kavanagh:2024lgq,Mitra:2025tag,Karydas:2025bkj,Sharpe:2026kfk}). In addition, there have been claims that the anomalous period decay of certain BH low-mass X-ray binary (BH-LMXB) systems and supermassive black hole binaries may be evidence for the presence of DM spikes~\cite{Chan:2022gqd,Kar:2023vqe,Ireland:2024lye,Chan:2024yht}. A key complication of this picture is that the inspiraling binary injects energy into the DM spike, potentially depleting it or disrupting it and reducing the expected friction by orders of magnitude~\cite{Kavanagh:2020cfn,Mukherjee:2023lzn,Lopez:2025eqz,Sharpe:2026nqq,Sharpe:2026kfk}. Understanding the co-evolution of the binary and spike is therefore essential to predict GW signatures of DM; to correctly assess and interpret claims of DM in the orbital decay of binaries~\cite{Scarcella:2025dsh}; and also, to predict the long-term survival of DM spikes~\cite{Karydas:2026ctq}.

For GW searches in particular, the detection of DM-induced effects will require precise waveforms. This in turn requires accurately predicting the loss of energy to an evolving DM environment. The effects induced by DM on GW signals accumulate over thousands to millions of orbits: performing full $N$-body simulations of these systems over a wide range of parameter space is computationally impractical~\cite{Mukherjee:2023lzn,Kavanagh:2024lgq,Scarcella:2025dsh}. 
While semi-analytic approaches have been developed in the literature~\cite{Kavanagh:2020cfn,Coogan:2021uqv,Lopez:2025eqz,Sharpe:2026nqq,Sharpe:2026kfk,Sharpe:2026tmp}, at present none of them gives a complete description.
We highlight the \HaloFeedback formalism~\cite{Kavanagh:2020cfn,HaloFeedback}, which tracks the isotropic distribution of the DM, updated through kicks in energy provided by close encounters with the orbiting compact object.  More recently, the formalism developed by Sharpe et al.~\cite{Sharpe:2026nqq,Sharpe:2026kfk,Sharpe:2026tmp} uses three-body simulations to estimate the ejection probability of DM particles as a function of their initial orbital parameters. These approaches do not directly calculate the energy loss due to dynamical friction but instead focus on deriving the evolution of the DM density profile. The energy loss (and therefore the relevant DM-induced signal) is then derived assuming that it scales as the local density. 

In this work, we simulate the evolution of circular binaries in DM spikes for more than $10^4$  orbits, over almost three decades in mass ratio, using Newtonian $N$-body simulations. We consider orbital radii at which GW emission is negligible, such that the binary evolves at approximately constant separation, always eroding the same region of the DM spike. We find that the energy loss rate due to dynamical friction initially decreases exponentially in time and then transitions to a power-law slope. Rescaled by the exponential timescale, the rates fall on a single curve for all binaries, allowing extrapolation to longer times and to smaller mass ratios.
We measure the exponential timescale, which we interpret as the inverse of the depletion rate, and derive for it a simple analytical expression in terms of the binding energy of the relevant orbits. We find that the rate depends only on the mass ratio and mildly on the slope of the spike profile, but not on the local density nor, when stated in units of the orbital period, on the orbital radius.

The simulations provide insights into the energy transfer mechanisms and evolution of the DM distribution through the early and late regimes, which are crucial for the development of fast co-evolution models in the near future. Importantly, we find that at late times the dynamical friction force may be much smaller than what would be naively inferred from the DM density. We identify populations of particles that are robust to depletion and do not contribute to dynamical friction. 

In Sec.~\ref{sec:DF_and_feedback}, we describe the transfer of energy between the binary and the DM spike and introduce the feedback problem.
In Sec.~\ref{sec:Simulations}, we describe the numerical simulations which we perform. Results for the evolution of the orbital energy are presented in Sec.~\ref{sec:OrbitalEnergy}. In Sec.~\ref{sec:Energy_transfer}, we study the response of the dark matter spike and model the depletion timescale.
In Sec.~\ref{sec:Consequences},
we compare to existing methods, discussing their limitations and the implications of our results for modeling physical systems.
Finally, in Sec.~\ref{sec:Outlook}, we discuss the outlook and next steps towards accurately computing the evolution of binaries embedded in DM spikes.

\section{Dynamical friction and feedback}
\label{sec:DF_and_feedback}

Here, we briefly review gravitational encounters between a massive body and the particles of a collisionless medium, in this case a DM spike (see e.g. Ref.~\cite{BinneyTremaine2008}).
We discuss how multiple encounters with the particles remove energy from the binary and how, through the same mechanism, energy is deposited in the DM spike. We also provide some initial considerations on how the binary energy and spike density are expected to evolve with time. 
The systems we will study consist of a primary compact object $m_1$ surrounded by a DM spike, through which a secondary mass $m_2$ travels on a circular orbit. In the following, we will make the assumption that this energy exchange can be treated locally, that is, that $m_2$ can be considered as traveling in a straight line through a uniform field of DM particles.

\subsection{Dynamical friction at fixed density}
\label{sec:DF}
Consider the secondary mass $m_2$ approaching a dark matter particle of mass $m \ll m_2$ at velocity $\vrelvec = \mathbf{v}_2 - \mathbf{v} $ and impact parameter $b$. The passage is a 2-body hyperbolic encounter: it preserves $|\vrel|$ and rotates $\vrelhatvec$ by an angle $\theta$, with $\tan (\theta/2)=  b_{90}/b $ and
\begin{equation}
    b_{90}= \dfrac{G m_2}{\vrel^2}\,, 
\end{equation}
the impact parameter that corresponds to a $90\degree$ deflection. The relative velocity varies by
\begin{equation}
    {\frac{\Delta\vrelvec}{\vrel} }= \left( \cos \theta -1 \right) \epara + \sin \theta \, \eperp \,,
    \label{eq:dvrel}
\end{equation}
where $\epara$ is along $\vrel$, $\eperp$ is the perpendicular direction in the plane of the encounter and 
\begin{equation}
  1- \cos \theta = \dfrac{2 }{1+ b^2/b_{90}^2} \, , \quad
    \sin \theta = \, \dfrac{2 \, b/b_{90}}{1+ b^2/b_{90}^2} \, .    
\end{equation}
For $b \gg \bn $ the deflection is small, $|\Delta\vrelvec|/\vrel \simeq 2 \bn/b \ll 1$. At $b \lesssim \bn $ the relative variation becomes of order unity, and for $b\rightarrow0$ $\vrelvec$ is reversed after the encounter, $|\Delta\vrelvec|/\vrel \rightarrow 2$.
 By momentum conservation, the velocity of the secondary varies by $\Delta \mathbf{v}_2 \simeq (m/m_2) \, \Delta \vrelvec $, so that $|\Delta \mathbf{v}_2| /  v_2 \ll 1$: for the secondary, all encounters are perturbative, including close ones with $b \ll \bn$. 
 
 The variation in kinetic energy of the secondary in one encounter is
 \begin{equation}
 \begin{split}
     \Delta E_2 &= \dfrac{1}{2} m_2 \left( 2 \mathbf{v}_2 \cdot \Delta \mathbf{v}_2 + |\Delta \mathbf{v}_2|^2 \right) 
     \simeq m \mathbf{v}_2 \cdot \Delta \vrelvec \\
     &= m \vrel \left[ \left( \cos \theta -1 \right) \mathbf{v}_2 \cdot \epara + \sin \theta \, \mathbf{v}_2 \cdot  \eperp  \right] \,\\
     & \equiv \Delta E_{2,\parallel} +\Delta E_{2,\perp} 
    \end{split}
 \end{equation}
 where in the first step we have neglected the quadratic term, suppressed by a factor $ (m/m_2)$.
The last line shows that $\Delta E_2$ receives two contributions, from the parallel and transverse components of the kicks. The orientation of the latter, $\eperp$, is set by the direction of the impact parameter. Assuming the impact parameters are isotropically distributed around $\vrelvec$, the transverse term $\Delta E_{2,\perp}$ averages out over many encounters and no net energy is transferred through it. With $\epara = \vrelhatvec $, the parallel term reads 
\begin{equation}
    \Delta E_{2,\parallel} =  - \frac{2\,m}{1+ b^2/\bn^2} \left( \mathbf{v}_2 \cdot \vrelvec  \right) \, .
    \label{eq:DE_single}
\end{equation}
Its average does not vanish and over many encounters it gives rise to a drag force on $m_2$, which is the dynamical friction. Within a medium of density $\rho$, encounters occur at a rate $(\rho/m)\,\vrel\,2\pi b\,\mathrm{d}b$; integrating over the impact parameter and velocity, we obtain~\cite{Chandrasekhar:1943I,BinneyTremaine2008}
\begin{equation}
  \Edot \equiv \frac{\langle \Delta E_2 \rangle }{ \Delta t}  = - \frac{4\pi G^2 m_2^2\,\rho\,\mathcal{C}_\mathrm{DF}}{v_2} \, ,
  \label{eq:EdotCH}
\end{equation}
where the coefficient $\mathcal{C}_\mathrm{DF}$ is given by 
\begin{align}
\label{eq:DF_coefficient}
    \mathcal{C}_\mathrm{DF} &= \int \ln \Lambda (\vrel) \frac{v_2^2}{\vrel^2}\left( \hat{\mathbf{v}}_2 \cdot \vrelhatvec\right)\,f(\mathbf{v})\,\mathrm{d}^3\mathbf{v}\,, \\
    \lnL &\equiv \frac12\ln\frac{b_{90}^2+b_{\max}^2}{b_{90}^2+b_{\min}^2} \, ,
\end{align}
and $f(\mathbf{v})$ is the normalized velocity distribution of the DM particles. The Coulomb logarithm $\lnL$ carries a dependence on the relative velocity and mass through $\bn$, and on the maximum and minimum impact parameters $b_{\max}$ and $b_{\min}$. We discuss the values of these parameters in \cref{sec:OrbitalEnergy}. Encounters with $b \gg \bn$ contribute an equal amount per logarithmic interval, $d \lnL /d \ln b \simeq 1$, while below $\bn$ the total contribution to $\lnL$ is small and finite, approximately $(\ln 2)/ 2 \simeq 0.35$.

 \subsection{Spike response and feedback}
\label{sec:feedback}

 In the same encounter described by \cref{eq:dvrel}, the dark matter particle velocity varies by $\Delta\mathbf v \simeq -\Delta\vrelvec$: the particle absorbs essentially the whole change of the relative velocity. Close encounters, $b \lesssim \bn$, are not perturbative for the particles, which undergo a strong deflection $\Delta\mathbf v /\mathbf v \sim 1 $. For $\vrel \sim (G m_1/r )^{1/2}$, these strong encounters cover a region of radius $\bn \sim (m_2/m_1) \, r$ around the secondary. 
The variation of kinetic energy of a dark-matter particle over one encounter is given by
 \begin{equation}
\begin{split}
\Delta E_{\rm DM} &= \dfrac{1}{2} m \left( 2 \mathbf{v} \cdot \Delta \mathbf{v} + |\Delta \mathbf{v}|^2 \right) \\
&= \scalebox{0.9}{$\displaystyle
\frac{m}{2} \Big( - 2 \vrel \left[\left( \cos \theta -1 \right) \mathbf{v} \cdot \epara + \sin \theta \, \mathbf{v} \cdot \eperp \right]
$}\\
&\qquad\qquad \scalebox{0.9}{$\displaystyle
+ \,|\Delta \vrelvec |^2\Big)
$}\,.
\end{split}
\end{equation}
In this case, the quadratic term cannot be neglected. We can write $\Delta E_{\rm DM}$  as
\begin{equation}
    \Delta E_{\rm DM} = \Delta E_{\rm DM, net} + \Delta E_{\rm DM, diff} 
\end{equation}
with
\begin{align}
        \Delta E_{\rm DM, net}  &=  \frac{2\,m}{1+ b^2/\bn^2} \left( \mathbf{v}_2 \cdot \vrelvec  \right) \, =  - \Delta E_{2,\parallel} \,,\\
         \Delta E_{\rm DM, diff}  &=  - \frac{2\,m \, \vrel \, b/\bn}{1+ b^2/\bn^2}  \left(\mathbf{v}\cdot\eperp\right)  =   - \Delta E_{2,\perp}  \, ,
\end{align}
 where we have grouped the quadratic term with the parallel one and we have used $\mathbf{v}\cdot\vrelvec +|\vrelvec|^2 = \mathbf{v}_2\cdot\vrelvec$ and $\mathbf{v}\cdot\eperp =\mathbf{v}_2\cdot\eperp$ to show the separate conservation of the two components. The average over many encounters, involving different particles, of the second term $\Delta E_{\rm DM, diff}$ vanishes, as before, by isotropy of the impact parameters. However, this term still changes the energy of individual particles in a non-negligible way: over many encounters, its effect is to diffuse them in energy. For encounters at impact parameter $b \gg \bn$ (the majority) we have  $\Delta E_{\rm DM, diff} \propto \bn/ b$ while  $\Delta E_{\rm DM, net} \propto \left( \bn/ b \right)^2$, so the diffusive component carries the largest part of the kick. 
The net energy injected into the spike is due to $\Delta E_{\rm DM, net}$ only and it is equal to the energy lost by the secondary
\begin{equation}
  \Edot_{\rm DM} \equiv \frac{\langle \Delta E_{\rm DM} \rangle }{ \Delta t}  = - \Edot  \,.
  \label{eq:E_conserve}
\end{equation}

As the system evolves, the ejection and redistribution of the dark-matter particles have an impact on the rate and strength of the encounters, and must be taken into account to predict how the friction evolves.

Based on \cref{eq:EdotCH,eq:E_conserve}, we can write a simple model for this feedback loop. Assume that removing a particle from the orbital region costs a fixed energy; then $ \dot \rho \propto - \Edot_{\rm DM} = \Edot$. Since $\Edot\propto -\rho$, we find that particles are removed at a constant rate per particle, $\dot \rho = - \kappa \rho$. If nothing else varies, the same proportionality implies $\ddot E = - \kappa \Edot$ or
\begin{equation}
  \Edot(t) = \Edotz\,e^{-\kappa t}\,,
  \label{eq:exponential}
\end{equation}
where $\Edotz$ is the initial value of the energy loss rate. That is, we would expect an exponential decay of the friction as the spike gets depleted. We will refer to the parameter $\kappa$ as the depletion rate, corresponding to a depletion timescale $\tau_\mathrm{dep} \equiv 1/\kappa$. As we will see, this model holds well for a few e-folds, but beyond that it predicts a much faster decay of the friction than what is observed. Two assumptions behind this derivation fail. First, the removal rate per particle is not constant: it drops as the more strongly interacting particles are removed first; second, proportionality between the energy loss and the local density $\rho$ breaks down as depletion progresses.

\section{Simulations}
 \label{sec:Simulations}

 \begin{figure*}[tb]
     \centering
     \includegraphics[width=\linewidth]{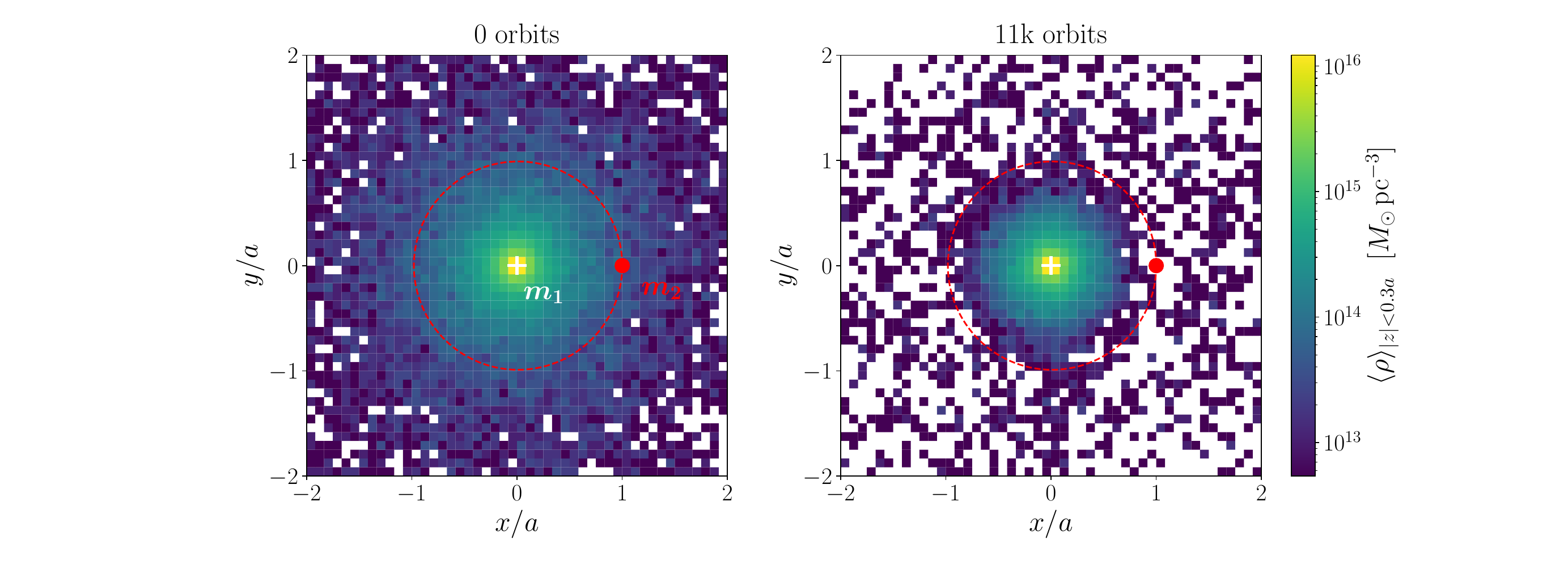}
     \caption{\textbf{Initial and Final Simulation Snapshots}. The density of the DM spike about the orbital plane in the \NbodyIMRI simulations, averaged over 32 realizations, for a mass ratio of $q = 10^{-2}$. Each pixel is $a/12 \simeq 10^{-8}$ pc in size and represents the density averaged in the vertical direction over $\pm 0.3 \, a $. The mass of each pseudo-particle is $ \simeq 7 \times 10^{-10} \, \Msun$; white pixels are empty in all realizations. \textbf{Left}: At the start of the simulations. \textbf{Right}: after 11000 orbits. The innermost region of the spike is largely unaffected, while the density close to the orbital radius is depleted by more than 90\%. The change in separation of the binary is imperceptible between the snapshots, but can be tracked precisely in the simulations, decreasing by roughly 1 part in $10^5$.}
     \label{fig:snapshot}
 \end{figure*}

\subsection{Code}

We use \textsc{NbodyIMRI}~\cite{NbodyIMRI,Kavanagh:2024lgq}, an $N$-body code written to simulate the evolution of binary systems within a dark matter spike.  The dark matter is represented
by $N_\mathrm{DM}$  pseudo-particles moving in the Newtonian gravitational
field of the two black holes. Pairwise interactions between DM particles are neglected and so is the force exerted by the particles on the primary mass $m_1$, which is only subject to the field of $m_2$.
This is motivated by the small DM mass enclosed by the orbit: in our setup it is $\sim10^{-6}\,M_\odot$, negligible compared with the masses of the primary and of the secondary.
The secondary mass $m_2$ is subject to the gravity of $m_1$ and to the sum of the forces from all particles. Gravitational wave emission is not included in the simulations. 

The potentials of $m_1$ and $m_2$ are softened. The primary behaves as a Plummer sphere, with characteristic radius $\epsilon_1=10^3 \, r_\mathrm{ISCO}$, while the secondary has its mass distributed within a sphere of uniform density, of radius $\epsilon_2=10^{-9} $ pc. For the smallest simulated $m_2$ values we have $\epsilon_2 > b_{90}$, which leads to an underestimate of the friction compared to the unsoftened system. However, this bias is well-understood, as we discuss in \cref{sec:linear}.

The code follows the Newtonian evolution of the masses using a leapfrog algorithm (see Ref.~\cite{Kavanagh:2024lgq} for details). In the specific implementation of \NbodyIMRI that we use, particles at large distances from the binary are evolved on a fixed timestep $\Delta t= T_\mathrm{orb}/1000$, where $T_\mathrm{orb}$ is the orbital period of the binary. Particles closer to the binary, at $r < a + r_\mathrm{Hill}$ (where $r_\mathrm{Hill}$ is the Hill radius of the secondary), evolve on much shorter timescales. These particles (and the BHs themselves) are advanced with $N_\mathrm{sub}=10$ sub-steps of the main step. Further details of this multi-step algorithm are given in \cref{sec:timesteps}.

\subsection{Setup}

The setup of our main set of simulations is loosely inspired (primary mass, orbital radius and DM profile) by the binary systems studied in Ref.~\cite{Scarcella:2025dsh}. We emphasize however, that the simulations are not intended to represent realistic binaries. The goal here is to use them as a test-bed to investigate the relation between depletion and dynamical friction. As we will discuss, our results generalize to different radii, spike normalizations and primary masses. They can also be extended to smaller mass ratios, relevant for IMRIs and EMRIs.

We simulate binaries consisting of a primary mass $m_1 = 10 \, \Msun$ and a secondary mass $m_2 < m_1$. We perform 18 sets of simulations, with $m_2$ taking log-spaced values between $m_2= 10^{-2} \Msun$ and $m_2= 7 \Msun$, so that the mass ratio spans $q \in [10^{-3}, 0.7] $. The binaries are initialized on a circular orbit of radius $a=10^{-7}\,\mathrm{pc}$, with orbital velocity $v_\mathrm{orb} = \sqrt{G (m_1 + m_2)/a}$. 

The DM spike is centered around the primary mass and described by a power-law profile, smoothly truncated beyond a radius $r_\mathrm{t}= 20 \, a$ to reduce computational cost:
\begin{equation}
  \rho(r) = \rho_\mathrm{bkg} \left(\frac{r}{\rsp}\right)^{-\gamma} \left(1 + \frac{r}{r_t}\right)^{-2}\,.
  \label{eq:spike}
\end{equation}
We use $\gamma = 9/4 $ as our benchmark slope.\footnote{This is characteristic of DM spikes formed around primordial black holes (PBHs)~\cite{Mack:2006gz,Eroshenko:2016yve,Adamek:2019gns,Green:2020jor}; spikes formed from the adiabatic growth of astrophysical BHs are expected to be only mildly steeper, $\gamma = 7/3$~\cite{Gondolo:1999ef}.}  
The normalization is set using the prescription described in Ref.~\cite{Scarcella:2025dsh}, so that the local DM density $\rho_\mathrm{bkg} \simeq 0.4 \, \GeV \, \cm^{-3}$ is recovered at the spike radius $\rsp$, with $\rsp \simeq 1 \,\pc$ for $m_1 =10 \, \Msun$. This profile corresponds to an initial density at the orbital radius of around $4\times 10^{-9} \,\gr \,\cm^{-3}$, or $2\times10^{15} \,\GeV \,\cm^{-3}$.

\begin{figure*}[tb!]
    \centering
    \includegraphics[width=\linewidth]{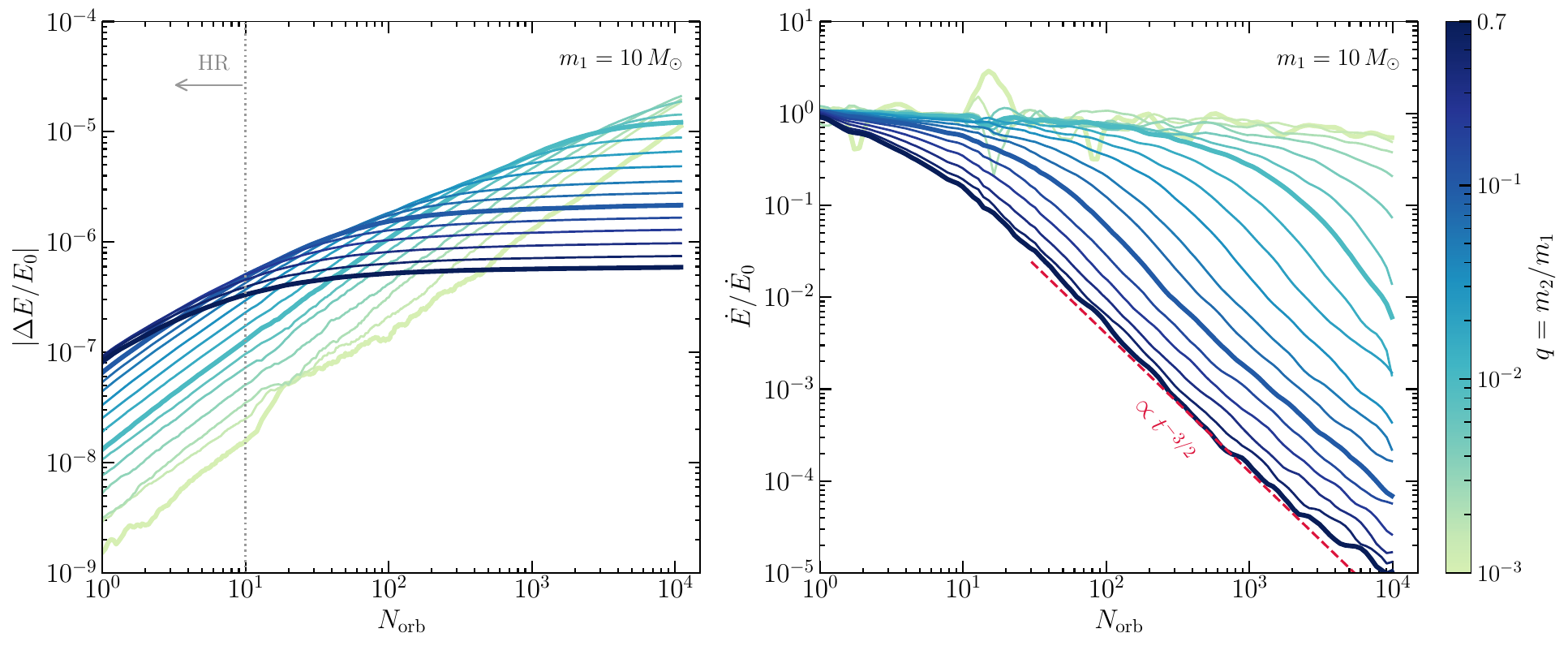}
    \caption{\textbf{Evolution of the orbital energy} of simulated binaries embedded in a dark matter spike. Darker colors correspond to larger mass ratios and values $q = \{10^{-3}, 10^{-2}, 10^{-1}, 0.7\}$ are plotted as a thicker line for visibility. \textbf{Left:} relative variation of the energy (absolute value). We notice two regimes: the initial linear decay transitions to a slower one. The transition happens at later times for smaller mass ratios (light colors). Notice the relative variation is at most $\mathcal{O}(10^{-5})$, corresponding to a negligible variation of the orbital radius. \textbf{Right:} first derivative of the energy, normalized by its initial value. For heavier secondary masses (dark), the derivative displays a $1/t^{3/2}$ scaling at late times (dashed red line). }
    \label{fig:deltaE}
\end{figure*}

The spike is sampled with $N=10\,000$ particles of mass $m \simeq 7 \times 10^{-10}\,\Msun$, whose positions and velocities are drawn by Eddington inversion from the equilibrium distribution function of the spike profile in the potential of $m_1$. The DM spike is initialized centered on $m_1$ and at rest in the center-of-mass frame.
At large mass ratio, defining the center of the spike becomes ambiguous, as $m_1$ orbits the center of mass. In the simulations, the inner part of the spike follows $m_1$ and orbits the center of mass, but the rest of the spike can be considered at rest in the center-of-mass frame. The DM is depleted along the path of the secondary, at radius $r_0=a/(1+q)$ around the center of mass.

For each $m_2$ value we run 32 realizations with independent initial conditions for the DM particles. The systems are evolved for $\Norb=11 \, 000$ orbits, equivalent to approximately 10 years of physical time. Once per orbit, we save snapshots of the binary configuration (positions and velocities) and the binned radial DM density profile about the center of mass. We also save 100 snapshots of the full DM particle states. \cref{fig:snapshot} shows, as an example, the initial and final configuration of the system for $q = 10^{-2}$.

In addition to the main runs, we perform high resolution (HR) simulations of the first 10 orbits, setting $N= 10^{6}$ and saving 20 snapshots per orbit. We run 16 independent realizations for each of the 18 $m_2$ values covered by the main set.  These HR runs allow us to follow the initial phase of the spike response, which happens at a faster rate, as well as to measure the magnitude of the initial friction generated by the un-depleted spike. 

Finally, to test the dependence on the absolute mass scale $m_1$, we simulate binaries with a primary mass $m_1 = 100 \, \Msun$, keeping the orbital radius and the spike profile unchanged. In this set, the mass of the secondary takes 6 log-spaced values between $m_2 = 0.22 \, \Msun$ and $m_2 = 70 \, \Msun$, in order to cover a similar $q$ range as the main simulations.

\section{Orbital energy decay}
\label{sec:OrbitalEnergy}

We follow the evolution of the orbital energy of the binary $E=\tfrac12\mu\,|\vorbvec|^2-Gm_1m_2/r$, which we evaluate from the positions and velocities of the two black holes at each snapshot, with $r$ their separation, $\vorbvec= \mathbf{v}_2-\mathbf{v}_1$ and $\mu$ the reduced mass. To obtain the evolution curves $E(t)$, 
we take the mean $E$ across the 32 realizations to reduce noise and replace the first 10 orbits with readings from the HR runs (see \cref{app:data_analysis}).

The evolution of the binary energy is shown in \cref{fig:deltaE}. The left panel displays the cumulative relative variation of the orbital energy as a function of the number of orbits. Each curve corresponds to a given mass of the secondary, darker colors indicating a heavier mass. The vertical line at 10 orbits indicates the point where the high-resolution runs are joined to the main runs. 
Notice that the relative energy variation is at most $\mathcal{O}(10^{-5})$ for all masses, meaning that the orbital radius can be considered fixed and the secondary is moving through the same region of the spike throughout the simulations.  
The right panel shows the evolution of the energy decay rate $\Edot$, obtained by differentiating the curves in the left panel, as detailed in~\cref{app:data_analysis}.

The family of curves in~\cref{fig:deltaE} displays a common behavior, which can be summarized as follows.

\textit{(i) Linear regime.} The initial phase is characterized by a constant decay rate $\dot E_0$. In this regime, feedback has not yet become relevant and the depletion of the spike is negligible. 
The initial decay rate $\dot E_0$ grows approximately quadratically with the secondary mass (see \cref{eq:EdotCH}). For the heaviest secondaries $m_2 \sim \mathcal{O}(0.1-1) \, m_1$, the initial phase only lasts a few orbits, since the injected energy is large and the spike is depleted at a fast rate. The lightest secondaries instead deplete slowly and we find $\dot E \approx \dot E_0$ for most of the simulation time.

\textit{(ii) Exponential regime.} 
Consistent with the expectation outlined in~\cref{sec:feedback}, as the spike depletion becomes relevant the energy loss transitions to an exponential regime. The characteristic depletion timescale $\tau_\mathrm{dep} = 1/\kappa$ (\cref{eq:exponential}) decreases with increasing $m_2$, since lighter companions deplete the spike more slowly. The timescale is discussed and modeled in \cref{sec:Depletion_Timescale}.

\textit{(iii) Power-law regime.} 
The exponential model predicts that the energy
loss saturates within a few depletion timescales, as $\dot E$ drops to zero exponentially. Instead, we observe that $\dot E$ decays more slowly, and the energy loss $\Delta E$ continues to accumulate at late times. As shown in the right panel of~\cref{fig:deltaE}, the decay rate transitions from an exponential to a power law, with $\dot E \propto 1/t^{\alpha}$ and $\alpha \simeq 1.5$ for the heaviest secondaries. 

We discuss the three regimes in more detail below.

\subsection{Linear regime (Chandrasekhar friction)}
\label{sec:linear}

\begin{figure}[tb]
    \centering   \includegraphics[width=.95\linewidth]{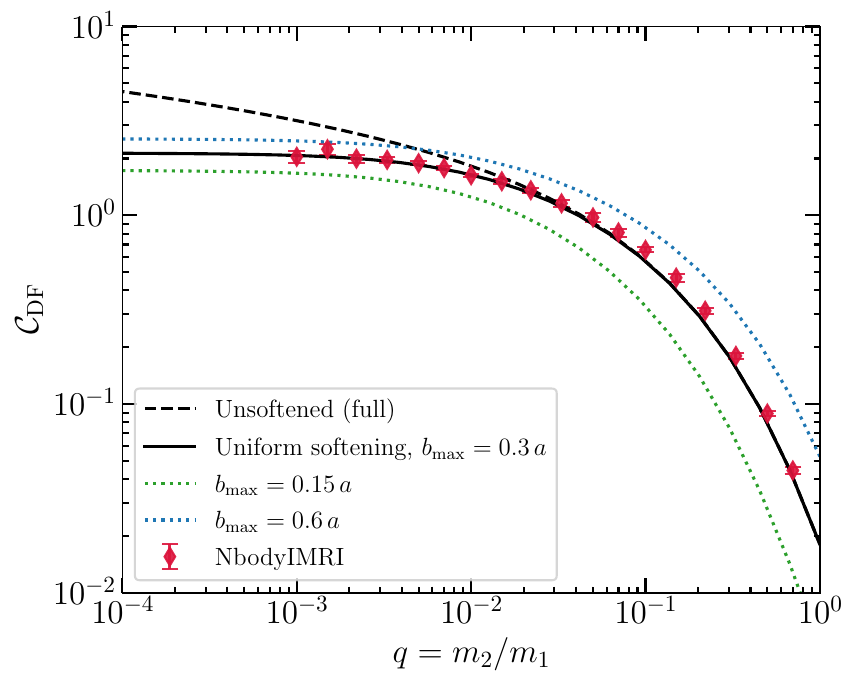}
    \caption{\textbf{Initial strength of dynamical friction.} Comparison between the initial energy decay rate and its theoretical expectation, expressed in terms of the dynamical friction coefficient $\mathcal{C}_\mathrm{DF}$ (\cref{sec:DF}). The simulation softening length $\epsilon_2= 10^{-9}$ pc reduces the friction at small $q$ by up to $\sim30 \%$.} 
    \label{fig:Clog}
\end{figure}

 We read the initial value of the energy decay rate $ \dot E_0$ through a linear fit to the $E(t)$ curves obtained from the HR simulations, which cover the first ten orbits
 (details are given in~\cref{app:data_analysis}). 
We find excellent agreement with the Chandrasekhar prediction (\cref{eq:EdotCH}). We present our results in terms of the measured dynamical friction coefficient,
$\CDFhat$, which we compute inverting \cref{eq:EdotCH}:
\begin{equation}
    \CDFhat = \dfrac{|\dot E_0| \, v_2}{4 \pi G^2 m_2^2 \rho_0 } \,. 
\end{equation}
Here, $\rho_0$ is the initial density of the spike at radius $r_0$ and $v_2$ the speed of the secondary.~\footnote{For large mass ratios, the radius at which the spike is depleted is $r_\mathrm{0}=a/(1+q) $. The velocity is that of $m_2$ in the center-of-mass frame, $v_\mathrm{2} =v_\mathrm{orb}/(1+q)$.}
In \cref{fig:Clog}, we show the measured $\CDFhat$ (red markers), with errors derived from those on the fitted $\dot E_0$.
We compare these measurements to the theoretical expectation, given in \cref{eq:DF_coefficient} (dashed curve). In practice, we evaluate this expression via Monte Carlo, drawing a large number $N_v$ of velocities $\mathbf{v}_i$ from the DM velocity distribution at radius $r_0$. We then compute
\begin{equation}
    \mathcal{C}_\mathrm{DF} = \frac{1}{N_v}\sum_i \ln\Lambda_i \frac{v_\mathrm{2}^2}{v_{\mathrm{rel},i}^2}\hat{\mathbf{v}}_{\mathrm{rel},i} \cdot \hat{\mathbf{v}}_\mathrm{2}\,,
\end{equation}
with
\begin{equation}
    \Lambda_i = \left(\frac{b_\mathrm{max}^2 + b_{90,i}^2}{b_\mathrm{min}^2 + b_{90,i}^2}\right)^{1/2}\,.
\end{equation}
We set the maximum impact parameter $b_\mathrm{max} = 0.3 \,a$~\cite{Kavanagh:2024lgq} and the minimum $b_\mathrm{min}=0$. Overall, the measurements agree with the prediction, and $\mathcal{C}_\mathrm{DF}$ is $\mathcal{O}(1)$ for $q\ll1$. At $q \gtrsim 0.1$ we observe reduced values of the coefficient, in agreement with the model:  $b_{90}$ grows to values close to $b_\mathrm{max}$, which reduces the log-interval in impact parameter that contributes to the drag (encounters below $b_{90}$ contribute only a small amount). 

At small $m_2$, we find that the measured friction falls slightly below the theoretical expectation assuming $b_\mathrm{min} = 0$.
This discrepancy is expected: in the \textsc{NbodyIMRI} simulations, the point mass is replaced with a uniform density sphere within a radius $ \epsilon_2= 10^{-9}\,\mathrm{pc}$, suppressing the acceleration. 
The effect becomes relevant when the softening length $\epsilon_2$ is larger than $b_{90}$ , which in our setup occurs for $m_2 \lesssim 10^{-1} \Msun$. 
To account for the effect of softening, we identify $b_\mathrm{min}=\epsilon_2$ and separately include the contribution of partially resolved softened encounters. 
From numerical experiments, we find that the parallel change in velocity for impact parameters $b < \epsilon_2$ is well fit by
\begin{equation}
    \Delta v_\parallel \approx 2 v_\mathrm{rel} \frac{(b/\epsilon_2)^2}{1 + (\epsilon_2/b_{90})^2}\,.
\end{equation}
This introduces an additional contribution to $\mathcal{C}_\mathrm{DF}$:
\begin{equation}
\label{eq:CDF_full}
     \mathcal{C}_\mathrm{DF}^{\rm soft} = \frac{1}{N_v}\sum_i \left[\frac{1}{4}\frac{\epsilon_2^2}{\epsilon_2^2 + b_{90,i}^2}\right]\frac{v_2^2}{v_{\mathrm{rel},i}^2}\hat{\mathbf{v}}_{\mathrm{rel},i} \cdot \hat{\mathbf{v}}_\mathrm{2}\,.    
\end{equation}
The softened theoretical curve, the sum of both contributions, is shown as a solid line in \cref{fig:Clog}: it agrees with the measurements at all values of $q$.

\subsection{A single curve across mass ratios}
\label{sec:universal}

\begin{figure*}[tb]
    \centering
    \includegraphics[width=\linewidth]{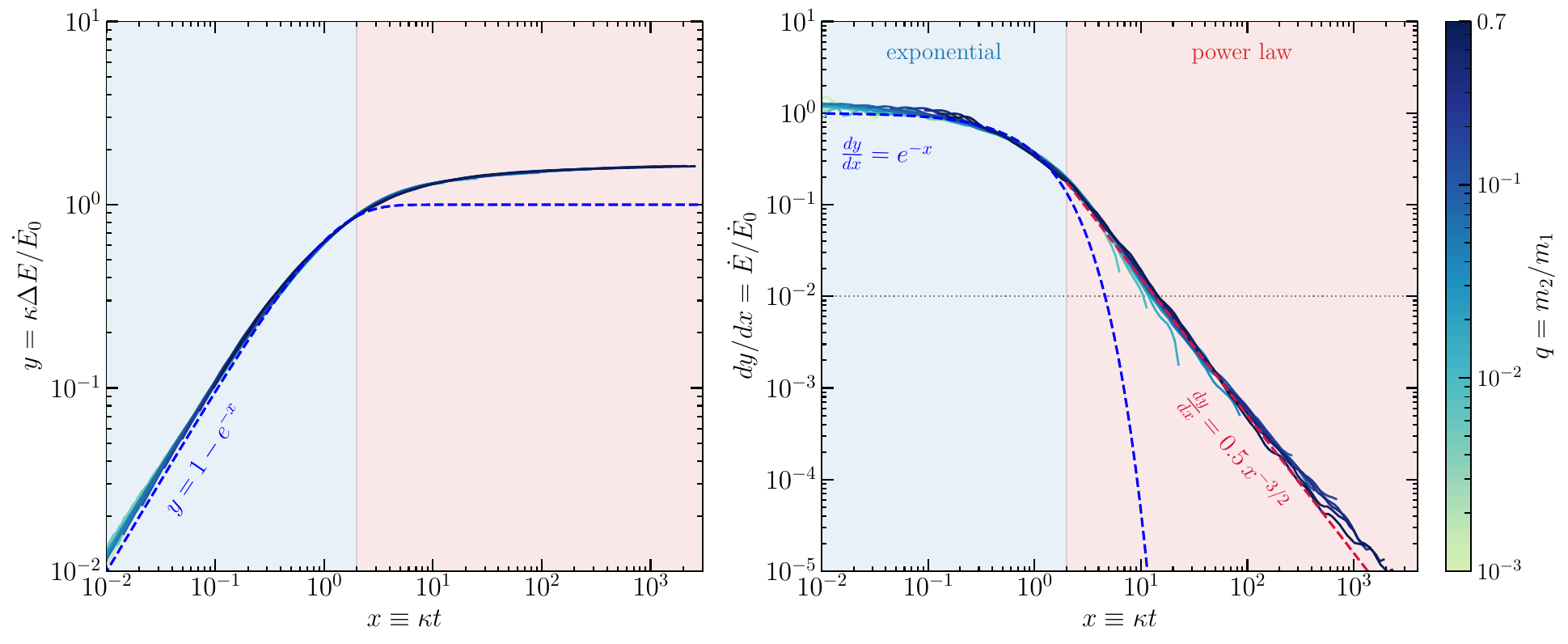}
    \caption{\textbf{Rescaled evolution of the orbital energy.} Same curves as in \cref{fig:deltaE} rescaled onto a single one, with time in units of the depletion timescale, $x\equiv\kappa t=t/\tau_{\rm dep}$. \textbf{Left}: energy lost by the binary, $y\equiv\kappa\,\Delta E/\dot E_0$ (amplitude from the superposition, see~\cref{app:data_analysis}). The curves collapse onto a single one.  \textbf{Right}: the energy-loss rate $\dot E/\dot E_0$. In both panels the dashed blue curve is the exponential model of \cref{eq:exponential}, and the shading marks the two regimes: for $x<2$ (blue) the rate follows the exponential; for $x>2$ (red) it follows the power law $0.5\,x^{-3/2}$ (dashed red). The dotted horizontal line marks $1\%$ of the initial rate, reached at $x\simeq13$.}
    \label{fig:registered}
\end{figure*}

The curves $\Delta E (t) $ displayed in~\cref{fig:deltaE} differ from one another only by a rescaling of the two axes.
Indeed all of them can be written as
\begin{equation}
\label{eq:dE_univ}
    \Delta E = \dot E_{0} \dfrac{F(\kappa t)}{ \kappa} \,, 
\end{equation}
with the same function $F$ for every mass ratio. Each curve is characterized by two mass-dependent parameters: $\kappa$, which
determines the timescale, and $\dot E_0$, which sets the amplitude and is close to
the initial energy-loss rate.\footnote{The $\dot E_0$ that optimizes the superposition along the y-axis differs from the measured initial decay rate by less than $30 \%$ in our data set, which justifies the identification.} We determine both sets of parameters by finding the optimal transformation that superposes
the curves. The rescaling leaves an absolute scale free: we fix it at one reference $q$ by setting $\kappa$ to the measured exponential decay rate for that curve. More details are given in \cref{app:data_analysis}.

The left panel of~\cref{fig:registered} shows the function $F(x)$, obtained as the superposition of the curves in~\cref{fig:deltaE}, rescaled as discussed.  
In the right panel, we show the evolution of the energy decay rate $\dot E / \dot E_0$ in terms of the rescaled time parameter $x \equiv \kappa t $.
The curves collapse onto a single one over more than five decades in rescaled time. This single curve allows us to clearly recognize the general behavior of the energy loss with time. 
The dashed dark blue curves on both panels are the prediction of the exponential decay model of \cref{eq:exponential}. 
We see that the energy loss rate decays exponentially for about two e-folding times, $x \lesssim 2$. 
After that, the decay rate follows a power-law scaling, consistent with an index of $-3/2$ as illustrated by the red dashed line. Consequently, rather than rapidly reaching a plateau as predicted by the exponential model, the orbital energy keeps decreasing through the simulation (left panel).

We obtain the following empirical form for the rate at which the binary loses energy to the spike, valid at fixed orbital radius:
\begin{equation}
   \dfrac{\dot E(t)}{\dot E_0 \;} \, \simeq
  \begin{cases}
    e^{- t/\tau_{\rm dep} }, &    t \lesssim 2  \, \tau_\mathrm{dep}\,, \\[4pt]
    0.5\left(\dfrac{t}{\tau_{\rm dep}}\right)^{-3/2}, & t\gtrsim2\,\tau_{\rm dep} \,.
  \end{cases}
  \label{eq:Edot_regimes}
\end{equation}
In this equation, $\dot E_0$ can be estimated as the friction expected from the un-depleted spike
(\cref{eq:EdotCH}). The depletion timescale $\tau_\mathrm{dep}=1/\kappa$ depends on the mass ratio and is given in~\cref{eq:kappa_T}. The simulations only reach $x \sim 10^3$. Beyond that, extrapolation is uncertain: we expect the DM reservoir that supports the friction through the late regime to eventually run out.

\subsection{Measurement of the depletion timescale}
\label{sec:Exp}

\begin{figure}[t]
    \centering
    \includegraphics[width=\linewidth]{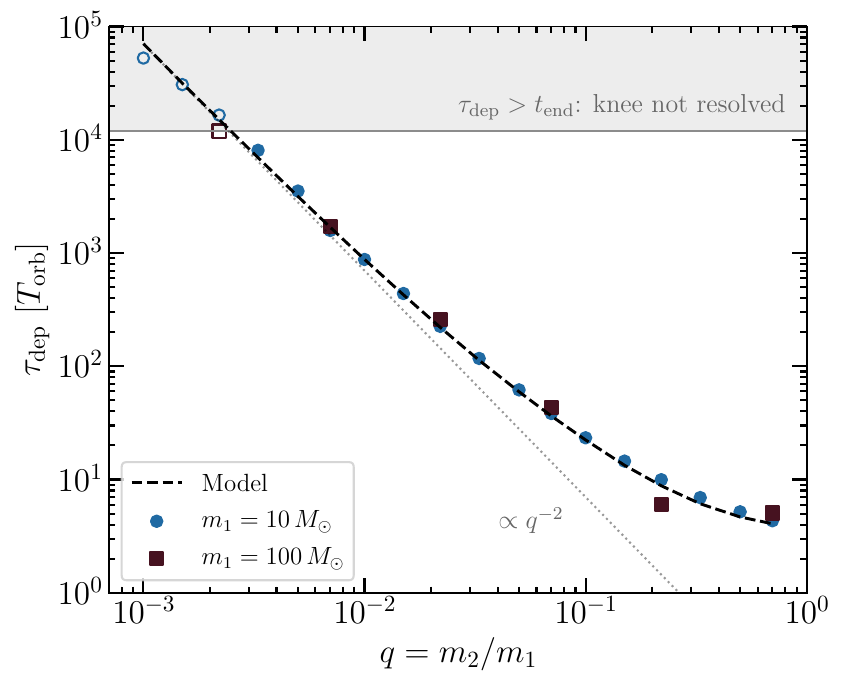}
    \caption{\textbf{Depletion timescale} $\tau_\mathrm{dep}=1/\kappa$ measured from the simulations. Blue dots are obtained from our main set of simulations, with $m_1 =10 \, M_\odot$. Dark squares are read from a verification batch with $m_1 =100 \, M_\odot$ and the same DM spike profile. The model is given by ~\cref{eq:kappa_T} and discussed in \cref{sec:Depletion_Timescale}.  Empty markers correspond to mass ratios for which the exponential regime is not fully resolved in the span of the simulation.}
    \label{fig:kappa}
\end{figure}

In \cref{fig:kappa} we show, as blue markers, the measured values of $\tau_{\rm dep}= 1/\kappa$ as a function of the mass ratio, in units of the orbital period $T_{\rm orb}$ (see \cref{app:data_analysis} for details). 
We find that $\kappa$ scales as $q^2$ for $q \ll 1$. At the smallest values of $q$, the simulation time is shorter than the typical depletion time (shaded region) meaning that the depletion is not fully resolved. Even so, the values of $\kappa$ extracted from the simulations match the overall $q^2$ trend. 

To verify that the timescale depends on the mass ratio alone, we perform simulations of binaries with $m_1 = 100 \, M_\odot$, six values of the mass ratio $q$, and the same DM spike profile and orbital parameters. The energy evolution curves of these binaries display the same behavior as the main set of simulations and can be rescaled onto the curves shown in \cref{fig:registered}. The transformation provides the measured timescales, which are shown as dark square markers in \cref{fig:kappa}.
They confirm that $\kappa$ is independent of the absolute mass scale (in units of $T_\mathrm{orb}$). 

The $q^{-2}$ scaling of the depletion timescale for $q \ll 1$ is consistent with previous arguments in the literature~\cite{Coogan:2021uqv,Sharpe:2026nqq}.
The black dashed line in \cref{fig:kappa} is the analytical model for the depletion timescale (\cref{eq:kappa_T}), which we derive and discuss in the following section. 

\section{Spike response}
\label{sec:Energy_transfer}

\subsection{Modeling the depletion time scale}
\label{sec:Depletion_Timescale}

As discussed in \cref{sec:feedback}, the rate $\kappa = - \mathrm{d} \ln \rho / \mathrm{d}t$ can be interpreted as the rate of particle ejection. Then, we can estimate it as the injected energy per particle per unit time divided by the average binding energy of one particle. Identifying the injected energy with the energy $\dot E_0$ lost by the binary, we have
\begin{equation}
  \kappa = \frac{|\Edot_0|}{E_{\rm res}} \,,
  \label{eq:budget}
\end{equation}
with $E_{\rm res}$ the binding energy of the reservoir. The problem becomes then to identify the DM population that receives the energy of the binary.

For a first estimate, let us assume $q \ll 1$. We write the energy of the reservoir as $E_{\rm res} =M_{\rm res} \bar\varepsilon $, where $M_{\rm res}$ is the mass of the reservoir and $\bar\varepsilon$ is the average energy per unit mass of the DM particles. We parametrize $M_{\rm res} =  \mathcal{W} \rho_0  r_0^3 $, where $\rho_0$ is the DM density along the path of $m_2$. With $\bar \varepsilon = G m_1 / 2 r_0$ and using \cref{eq:EdotCH} with $v_2^2 =G m_1/r_0$ for $\dot E_0$, we obtain
\begin{equation}
  \kappa  \simeq \dfrac{16 \pi^2}{\mathcal W} \,  \dfrac{q^2 }{T_\mathrm{orb}}  \mathcal{C}_{\rm DF}  \, , \quad q \ll 1 \,.
  \label{eq:kappadim}
\end{equation}
The correct order of magnitude for $\mathcal{W}$ can be obtained relating the mass of the reservoir to the spike mass enclosed by $r_0$. For the undepleted spike, this is $ M_{\rm res} = \xi M_{\rm enc}(<r_0)= \xi 4\pi\rho_0 r_0^3/(3-\gamma)$. This gives $\mathcal W = \xi  4 \pi / (3- \gamma)$; fitting to the data we find $\xi \simeq 1.3$. Note that considering instead the mass contained in a torus of radius $b_\mathrm{max}$ around $r_0$ gives $\mathcal W$ an order of magnitude too small.

A more refined description, and an explicit form for $\mathcal{W}$, can be obtained if we identify the reservoir in \cref{eq:budget} with the population of particles whose orbits cross that of the secondary. The full computation is given in \cref{sec:app:binding}. An orbit of semi-major axis $a$ and eccentricity $e$ spans $r\in[a(1-e),a(1+e)]$, so it crosses a circular orbit of radius $r_0$ iff $2a>r_0$ and
$e> e_{\min}\equiv |1-r_0/a| $. The binding energy in crossing orbits is given by
\begin{equation}
  E_{\rm cross}(r_0)=\int_{r_0/2}^{\infty}\!da\int_{e_{\min}(r_0)}^{1}\!de\;\mathcal M(a,e)\,\frac{Gm_1}{2a} \, ,
  \label{eq:Ecross_int}
\end{equation}
where $\mathcal M(a,e)$ is the differential mass of the particles in the orbital parameters $a, e$. It is obtained by integrating the phase-space density $f(\mathcal{E},\mathcal{L})$.
We compute $E_{\rm cross}$ for the initial density profile. Assuming isotropy, $f$ depends only on the energy, $f=f(\mathcal{E})$. For a power-law profile, we have~\cite{Edwards:2019tzf}
\begin{equation}
  f(\mathcal{E})=\frac{\rho_0}{(2\pi)^{3/2}}\,\frac{\Gamma(\gamma+1)}{\Gamma(\gamma-\tfrac12)} \Big(\frac{Gm_1}{r_0}\Big)^{-\gamma}\mathcal{E}^{\gamma-3/2} \, .
\end{equation}
Integrating for $\mathcal M(a,e)$ and using \cref{eq:Ecross_int} we obtain 
\begin{equation}
    E_{\rm cross}(r_0)=  \mathcal{W}_\mathrm{cross} \, \rho_0\,r_0^3\,\frac{Gm_1}{2r_0} \,,
\end{equation}
with $ \mathcal{W}_\mathrm{cross} = 4\pi^{3/2}\,\Gamma(\gamma-1)/{\Gamma(\gamma-\tfrac12)}$ ($\gamma>1$).
\begin{figure*}[t]
    \centering
    \includegraphics[width=\linewidth]{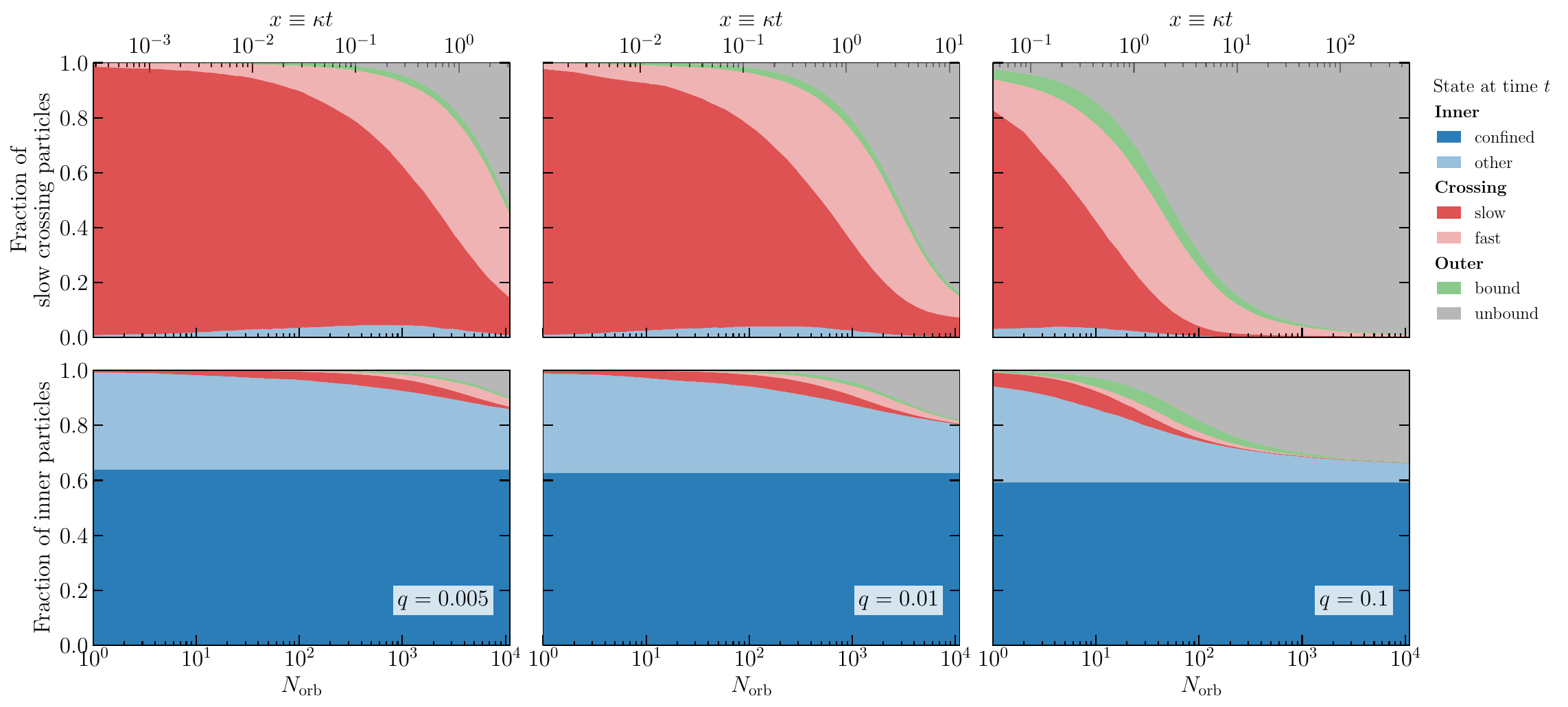}
    \caption{\textbf{Evolution of different components of the DM population.} The DM particles can be categorized into different components: inner particles (blue) have orbits with apoapsis less than the orbital radius of the binary; crossing particles (red and pink) have orbits which cross the orbital radius; outer particles (green) have orbits with periapsis greater than the orbital radius; and unbound particles (gray) have been ejected from the system. In the top (bottom) row, we show the fate of particles which are initially (orbit zero, not shown) on slow crossing (inner) orbits. From left to right, we show increasing mass ratios $q$.}
    \label{fig:components}
\end{figure*}
Then, using \cref{eq:budget}, the depletion rate can be expressed as
\begin{equation}
  \kappa T_\mathrm{orb}  =  \frac{4\pi^{\frac12}  \, \Gamma(\gamma-\tfrac12)}{\Gamma(\gamma-1)}\,q^2\, \mathcal{C}_{\rm DF}(q) \,, \quad q \ll 1.
\end{equation}
To extend this expression to large $q$, we follow the same derivation leading up to \cref{eq:kappadim}, but use $r_0=a/(1+q)$, $v_2= v_\mathrm{orb}/(1+q)$ and set $\bar \varepsilon = G m_\mathrm{tot} / 2 r_0$. Using $\mathcal{W}= \mathcal{W}_\mathrm{cross}$ as derived above, we find
\begin{equation}
  \kappa T_\mathrm{orb}  =  \frac{4\pi^{\frac12}  \, \Gamma(\gamma-\tfrac12)}{\Gamma(\gamma-1)}\,q^2 (1+q) \, \mathcal{C}_{\rm DF} \, .
  \label{eq:kappa_T}
\end{equation}
In \cref{fig:kappa} we compare this model to the data, using \cref{eq:DF_coefficient} (with softening) for $\mathcal{C}_{\rm DF}$, finding excellent agreement. 

\cref{eq:kappa_T} implies that the depletion rate, in units of the orbital period, depends on $q$ and mildly on the slope of the spike, but not on the total mass, local density or orbital radius. Although the Coulomb logarithm contains $m_2$ through $b_{90}$, it depends only on ratios of lengths: $b_{90}/a\sim q$ and $b_{\rm max}\propto a$, so
$\ln\Lambda$ is a function of the mass ratio alone. We have also verified, using similar sets of simulations, that as the radius of the binary is varied, the depletion timescale is proportional to the orbital period. 

The estimate of $\mathcal{W}_\mathrm{cross}$ is most accurate for steep spikes. For shallower profiles a
growing share of the binding energy resides in wide crossing orbits, which interact only weakly with the secondary, and a cutoff should be imposed (see~\cref{sec:app:binding}). The expression breaks down at $\gamma=1$, where the binding energy in crossing orbits diverges.
The derivation we presented here holds for a circular orbit in an isotropic power-law spike, but the reasoning is more general: the depletion rate follows from the initial friction (estimated through \cref{eq:EdotCH}) and the binding energy of the orbits that cross the path of the secondary. The computation of the depletion rate can then in principle be extended to eccentric binary orbits and anisotropic distributions; we leave this for future work.

\subsection{Particle removal per orbit class}
\label{sec:Classes}

Next, we discuss the evolution of the orbits of the DM particles. We save 100 snapshots of the full configuration, approximately log-spaced in time, which hold the position and velocity of each particle.
We divide the particles into three classes, based on whether or not they intersect the orbit of $m_2$, at $r_0$: 
\begin{enumerate}
    \item inner orbits: $r_a< r_0$ ,
    \item crossing orbits: $r_p<r_0<r_a$ ,
    \item outer orbits: $r_p> r_0$ ,
\end{enumerate}
where $r_{\rm a}$ and $r_{\rm p}$ are the apocentre and pericentre of the Kepler orbit about $m_1$ and $r_0$ is the radius of the orbit of $m_2$ about the center of mass. We further divide the crossing population into slow and fast classes, comparing their speed to that of $m_2$. While both classes interact with the secondary, we expect the former to dominate the friction. Details are given in \cref{sec:app:classes}. The classification assumes that each particle moves on a Kepler orbit about $m_1$, with $m_2$ as a perturbation. This holds for small mass ratios. As $q$ grows, the potential departs from that of a single point mass, the pericentre and apocentre are no longer well defined, and the classification loses its meaning. We therefore restrict this analysis to $q \leq 0.1$.

Particles are labeled based on their initial conditions at the start of the run.
At each subsequent snapshot, they are labeled as unbound if their energy about $m_1$, with velocities taken in the centre-of-mass frame, is non-negative:
\begin{equation}
  \tfrac12 \mathbf{v}^2-\frac{G\, m_1}{|\mathbf x - \mathbf x_1|} \geq 0 ,
  \label{eq:class_unbound}
\end{equation}
where $\mathbf{x}$ and $\mathbf{x_1}$ are the position of the particle and of the primary mass, respectively. The bound particles are classified again at each epoch and we keep track of how they transition between classes.  

In \cref{fig:components} we show the evolution of two components at three binary mass ratios, $q=0.005, 0.01, 0.1$. In the top row, we follow particles initially classified as slow crossers, the class that we expect to dominate the friction. At the smallest mass ratio, most of these particles ($\sim85 \%$) are not unbound directly. They are first heated into wider orbits (classified as \textit{fast crossing}) and from there further heated into the \textit{outer} or unbound class. For larger mass ratios, direct ejection is more common but still not dominant (about $30$--$40 \%$ at $q = 0.01$--$0.1$). 
In all cases, the majority of slow crossers are unbound after a few depletion timescales. 

In the bottom row, we follow the particles initially on inner orbits. Unlike the crossing class, most of the inner particles remain bound. About $60\%$ of this class (dark blue) is confined around $m_1$. In the potential of a circular binary particles conserve the value of the Jacobi integral, $E_{\rm J} = E_\mathrm{p}-\Omega L_{z, \rm p}$, where $E_\mathrm{p}$ and $L_{z, \rm p}$ are the energy and angular momentum of the particle in the centre-of-mass frame and $\Omega$ is the angular velocity of the binary~\cite{BinneyTremaine2008}. A particle with $E_{\rm J}$ lower than the value of the effective potential at the Lagrange point $L_1$ between the two black holes cannot leave the region around $m_1$. This condition defines the dark blue region: indeed none of the particles in this region is unbound during the simulations.

Part of the remaining particles is slowly depleted. The large majority are not ejected directly: they first transition to slow crossers, and from there to the fast crossing class or to the outer and unbound ones (direct ejection becomes more common at large mass ratios: at $q= 0.1$ it concerns $\sim20 \%$ of ejected particles). The inner orbits act as a reservoir that refills the slow crossing class and sustains, at least in part, the friction at late time. 

We can conclude that the majority of the interior of the spike is robust to disruption from a secondary orbiting at approximately fixed radius. This is largely a consequence of the conservation of the Jacobi integral for test particles in a rotating potential. This protection is specific to circular binaries: for an eccentric binary $E_{\rm J}$ is not conserved. Studies of orbital stability in eccentric binaries~\cite{Holman:1998kq} nevertheless indicate that orbits well inside the pericentre of the secondary remain stable, so we expect a smaller protected population in that case as well.
We also notice that asymptotically a somewhat larger fraction of particles than those protected by $E_{\rm J}$ appear to remain on inner orbits (an additional $\sim10 \%$). 
We conjecture that these particles lie outside the band around the orbit of $m_2$ in which its resonances overlap~\cite{Wisdom1980}. Outside this band most orbits are regular, the perturbation from $m_2$ is periodic, and no net energy is exchanged~\cite{TremaineWeinberg1984}.

We note that interactions between the particles, gravitational or of other nature, not included in the simulations, can potentially alter the stability of the inner region.

\subsection{Feedback on the dynamical friction}
\label{sec:density}

\begin{figure}[t]
    \centering
    \includegraphics[width=\linewidth]{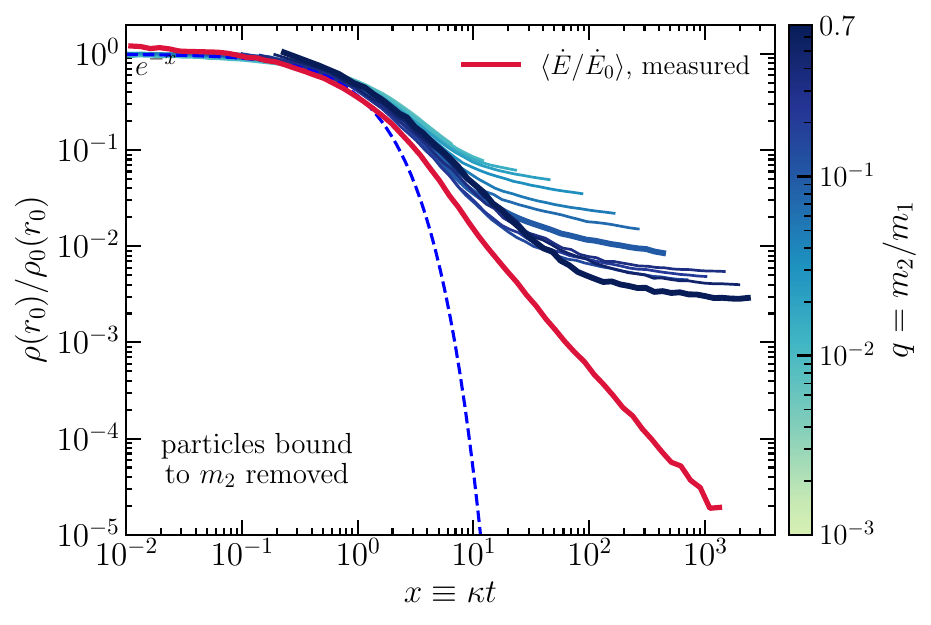}
    \caption{\textbf{Evolution of the DM density} at the orbital radius of the secondary $r_0$, averaged over a spherical shell of half-width $0.15 r_0$. Here $\rho_0$ is the initial density and the evolution is presented as a function of rescaled time $x = \kappa t = t/\tau_\mathrm{dep}$ (see \cref{fig:kappa}). For comparison, exponential depletion is shown as a dashed blue curve, while the scaling of the energy loss $\dot{E}$ observed in the simulations is shown as a solid red line.
    }
    \label{fig:rho0}
\end{figure}

Initially, as particles get removed from the orbital region, the friction remains proportional to the local density. This leads to its exponential decay, as discussed in \cref{sec:feedback}. After a few e-folds, however, the proportionality no longer holds. In \cref{fig:rho0} we compare the average over $q$ of the normalized energy loss rate (red curve) to the density at the orbital radius, where the spike is maximally depleted. 

The density is obtained by binning the particles in a spherical shell around $r_0$. The density measured in a torus around $r_0$ follows the same evolution. As $q$ grows, we observe an increasingly populated ``cloud'' of particles that are bound to the secondary and accompany it in its orbit. For large $q$, they dominate the average density in the shell at late time. In the curves of \cref{fig:rho0}, we have excluded them from the particle count. Details are given in~\cref{app:density}.

The local density follows the energy-loss rate for a few e-folds, but then flattens out while the friction falls orders of magnitude below it. Analyzing the DM states, we find that the particles that contribute to the density but not to the friction fall mainly into two groups: 

\begin{enumerate}
    \item High-speed encounters. Particles that have high speed relative to $m_2$ and are therefore weakly coupled. They are depleted more slowly and contribute little to the friction. Most of the density is due to particles on retrograde orbits of size similar to $r_0$; particles on wide orbits, which cross the orbital radius at high speed, contribute little to the density. 
    \item Particles locked on resonant orbits (mostly 1:1 and 2:1). These make up a few percent of the initial local density, exchange no net energy with the secondary and persist throughout the simulation. 
\end{enumerate}

Conversely, the late-time energy loss in the power-law tail is not carried by the particles near $r_0$. Measuring the energy gained by each particle directly from the saved states, we find that at $\kappa t \gtrsim 15 $ most of the energy lost by the binary goes either to particles on outer orbits, with pericentres larger than $r_0$, or to particles on inner orbits. These particles do not cross the orbit of the secondary and interact with it only through distant encounters. The density at $r_0$ is therefore no longer a measure of the friction at late time.

\section{Consequences for the modeling of physical systems}
\label{sec:Consequences}

\subsection{Dephasing of gravitational wave signals}

The most promising systems for the detection and study of DM spikes are the IMRIs that LISA~\cite{LISA:2022yao} will observe with gravitational waves. It is natural to ask how the results of this work transfer to these systems. The primary mass in these binaries is a supermassive or an intermediate-mass black hole (SMBH and IMBH); however, we have shown that our results are independent of the absolute mass scale. More importantly, in those systems gravitational wave emission is large and the binaries inspiral through the observational window: depletion affects progressively inner regions of the spike, unlike what happens in our simulations. Therefore, we start by comparing the timescale over which LISA binaries can be assumed to evolve at approximately fixed radius to the depletion timescale, computed through~\cref{eq:kappa_T}. 

\begin{figure}[t]
    \centering
    \includegraphics[width=\linewidth]{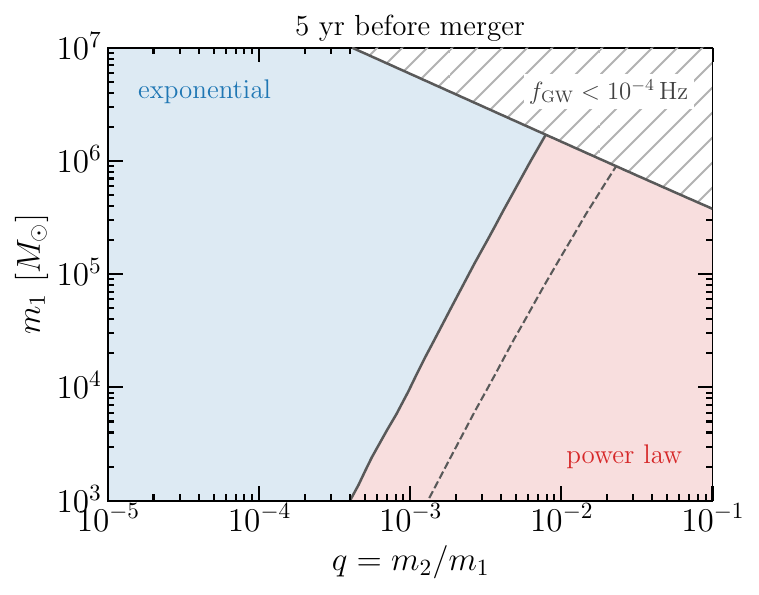}
    \caption{\textbf{Depletion Regimes in the LISA Gravitational Wave Band.} We compare the depletion timescale $\tau_\mathrm{dep}$ with the timescale $\tau_\mathrm{\delta}$ for the system to inspiral by $\delta=10\%$ of its initial radius, starting at 5 years to merger. In the blue region, $x \equiv \tau_\delta/\tau_\mathrm{dep}< 2$ and the dynamical friction is in the early exponential phase of depletion. In the red region, $x > 2$, and the system enters the power-law suppression regime. The dashed line marks $x = 13$, to the right of which the friction falls below $1\%$ of its initial value. In the gray hatched region in the upper right, the GW emission of the binary does not lie in the LISA band 5 years from merger.}
    \label{fig:LISA_band}
\end{figure}

The comparison is illustrated in~\cref{fig:LISA_band}. We consider systems which begin 5 years from merger, for which the final phase of the inspiral is observable in the LISA mission time. For a circular binary at a time $\tau_{\rm m}$ before merger, the GW frequency is 
\begin{equation}
  f_{\rm GW}=\frac{1}{\pi}\left(\frac{5}{256\,\tau_{\rm m}}\right)^{3/8}
  \left(\frac{G\mathcal{M}_c}{c^3}\right)^{-5/8}
\end{equation}
where $\mathcal{M}_c=({m_1\,q^{3/5})/(1+q)^{1/5}}\,$ is the chirp mass. 
For the systems considered here the frequency lies between $10^{-4}\,$Hz, the lower edge of the LISA band, and about $0.1\,$Hz. The time required for the binary to inspiral by a fraction $\delta = \Delta r/r_i$ of its initial separation, purely due to GW emission, is
\begin{equation}
  \tau_{\delta}=\tau_{\rm m}\left[1-\left(1-\delta\right)^4 \right].
\end{equation}
We use as reference $\delta=0.1$, which gives $\tau_{\delta}\simeq1.7\,$yr for $\tau_{\rm m}=5\,$yr. The depletion rate follows from \cref{eq:kappa_T}
\begin{equation}
  \kappa \simeq 2\pi^{1/2}
  q^2(1+q)\,\mathcal{C}_{\rm DF}\;f_{\rm GW}\,,
\end{equation}
where we have used $T_{\rm orb}=2/f_{\rm GW}$ and the fact that the ratio of gamma functions in \cref{eq:kappa_T} is close to unity for typical spike indexes $\gamma \simeq 7/3 $. The rescaled time $x =\kappa\,\tau_{\delta}$ determines the regime through \cref{eq:Edot_regimes}.
For $q\ll1$ we can write it as
\begin{equation}
\begin{split}
  x \simeq & \, 0.72\; \mathcal{C}_{\rm DF} \left[1-(1-\delta)^4\right] \times\\
  &\left(\frac{q}{10^{-3}}\right)^{13/8}
  \left(\frac{m_1}{10^{5}\,M_\odot}\right)^{-5/8}
  \left(\frac{\tau_{\rm m}}{5\,{\rm yr}}\right)^{5/8}.
\end{split}
\end{equation}
The regions where the system remains in the initial exponential phase ($x<2$) and where it reaches the power-law regime ($x>2$) are shaded in blue and red in \cref{fig:LISA_band}.
We find that, at 5 years to merger, systems with small mass ratios ($q\lesssim10^{-4}$) are depleted only by a small amount while the orbit shrinks by $\delta = 10\%$, so the dynamical friction remains in the early exponential regime. The depletion rate per orbit grows as $q^2$, and for larger mass ratios (typically $q\gtrsim10^{-3}$) the system goes through many depletion times in the same interval: it enters the power-law regime ($x>2$) before the orbit has changed appreciably. At fixed time to merger, a binary with a heavier primary orbits at a lower frequency, so it completes fewer orbits within $\tau_{\delta}$ and a larger mass ratio is needed to reach the same level of depletion. Closer to merger the inspiral is faster and less depletion takes place, so the boundaries shift towards larger $q$. The opposite is true for systems observed earlier in the inspiral. 

Taken at face value, \cref{fig:LISA_band} suggests that for the systems in the blue region, which includes the most interesting parameter space for the detection of DM spikes, the exponential decay of \cref{eq:Edot_regimes} is enough to predict the friction
analytically, including the effect of depletion. This assumes, however, that the binary finds an unperturbed spike at each radius. Instead, the orbits that cross the path of the secondary at a given radius also extend to larger radii, where many of them will have been depleted earlier in the inspiral. If the crossing orbits have already been largely removed, the friction may be closer to the late-time regime than \cref{fig:LISA_band} indicates, and the processes that sustain the power-law tail become relevant. We leave the analysis of an inspiralling binary for future work.

\subsection{DM spikes in Low-Mass X-ray Binaries}

As a direct application of our analysis, we mention the anomalous period decay reported in BH Low-Mass X-ray Binaries (BH-LMXBs) and interpreted as evidence of the presence of DM spikes around BHs in the solar neighborhood~\cite{Chan:2022gqd,Kar:2023vqe,Ireland:2024lye,Xie:2026rpr}.
In a previous work~\cite{Scarcella:2025dsh}, we simulated the evolution of the binaries for about 6000 orbits, finding that over this period the friction was reduced by about two orders of magnitude. This raised the value of the initial spike index required to sustain the observed decay: from the shallow $\gamma \sim 1.6$--$1.8$ values inferred in the literature to a steeper $\gamma \sim 2.2$--$2.3$. Here, applying the analysis of \cref{sec:universal}, we can extend this result to longer timescales. Consider for example System A (XTE J1118+480), with $q\simeq 0.02$ and $T_\mathrm{orb} \simeq 0.17$ days. In Ref.~\cite{Scarcella:2025dsh} its evolution was followed for the equivalent of about 3 years. Using \cref{eq:kappa_T}, the depletion timescale is $\tau_\mathrm{dep}\simeq 200 \, T_\mathrm{orb}$; restricting to the values of $x=\kappa t$ covered by our simulations (\cref{fig:registered}), we expect the friction to decay to a fraction $\sim 10^{-5}$ of its initial value by $x \simeq 10^3$, corresponding to about $2 \times 10^5$ orbits or $\sim 100$ years. This already pushes the required value of the initial density to about 3 orders of magnitude higher than the ones inferred in Ref.~\cite{Scarcella:2025dsh} and than what typical spike profiles would predict. An extrapolation to longer timescales is beyond the scope of this work.

\subsection{Comparison to existing computational methods}

The main goal of our study is to enable the efficient and accurate computation of the energy loss of binaries to a dark matter environment. Here we compare our results with existing computational approaches.

The \textsc{HaloFeedback} formalism~\cite{Kavanagh:2020cfn,HaloFeedback} evolves the distribution function of the DM, $f(\mathcal{E})$, under the energy kicks received in  encounters with the secondary, within a maximum impact parameter. The transverse kicks, which average out at the population level but induce diffusion (\cref{sec:feedback}), are not included.
The DM is assumed to remain spherically symmetric and isotropic, assumptions that, as we discussed, are broken at late time (see \cref{sec:density}).  In the formalism, once the states within the maximum impact parameter have been removed, nothing replaces them: the friction falls off fast and the energy loss saturates. Our simulations instead show a slow power-law decay of friction at late time. It was already shown in~\cite{Kavanagh:2024lgq} that including the stirring effect from the slow variation of the potential of the binary replenishes the interacting states and prevents the friction from vanishing.  We performed Monte Carlo experiments, which confirm that the friction decays as a power law at late times when stirring is included, and also show that the transverse kicks alone are sufficient to produce a power-law tail. 

A different approach was developed by Sharpe et al.~\cite{Sharpe:2026nqq,Sharpe:2026kfk,Sharpe:2026tmp}, who follow individual DM particles in the field of the binary with three-body simulations, and determine the probability that they are ejected. In Ref.~\cite{Sharpe:2026nqq}, the ejection probability per orbit is found to scale as $q^2$ for small mass ratios and, through the inclination dependence, to be lower for retrograde than for prograde orbits, results which agree with our findings. 
It was pointed out in Ref.~\cite{Karydas:2026ctq} that a constant ejection probability per orbit implies an exponential depletion, whereas our simulations show a transition to a power law. In the first version of the method of Sharpe et al., Ref.~\cite{Sharpe:2026nqq}, the probability per orbit is constant for a given particle but depends on its orbital parameters, so the spike is depleted as a superposition of exponentials. The comparison with full three-body inspirals in Appendix~G of Ref.~\cite{Sharpe:2026nqq} supports this description; however, it concerns a case in which the inspiral timescale is shorter than the depletion time, and therefore does not probe the late regime. We note that an ejection probability fixed by the initial orbit cannot describe the migration of particles between orbit classes before they are removed, which we observe in our simulations (\cref{sec:Classes}). However, we expect the version of the method implemented in Ref.~\cite{Sharpe:2026tmp}, which follows each particle through the whole inspiral, to capture these non-ejecting encounters with the secondary and, in principle, also to be able to reproduce the late-time scaling that we observe, when applied to systems with slower inspiral or faster depletion rate. 

The method of Sharpe et al. is designed to predict which particles survive, not the reaction on the binary: the DM particles are test particles, and the energy loss is obtained afterwards from the surviving density.
This last step is shared with \textsc{HaloFeedback} as it is used in practice: the density of the DM is evolved, and the friction is then taken to be proportional to its local value. Our simulations show that this assumption only holds in the early exponential regime, while the crossing orbits are being depleted. Afterwards, the friction significantly departs from the value implied by the local density. These results suggest that estimating the evolution of the density is not sufficient and an accurate prediction of the energy loss through a full inspiral requires following the full phase-space evolution of the DM distribution.

\section{Conclusions and Outlook}
\label{sec:Outlook}

The environments of black holes are promising targets to study the nature of dark matter with GW observatories such as LISA. Detecting the presence of DM requires the computation of accurate waveform templates that include the energy loss to the dark matter. In this work, we have performed and analyzed N-body simulations of binaries in DM spikes to systematically follow the coevolution of DM spikes and binaries. These are too computationally expensive to simulate the full inspiral of binaries, over millions of orbits, as interpreting LISA data requires. The purpose of the analysis presented here is to inform and calibrate semi-analytical computational tools which will enable the fast computation of waveforms and sampling of parameter space.

Our main result is the measurement and modeling of the depletion timescale, which our model reproduces to within about $15 \%$ with no fitted parameters. Measured in orbital periods, this timescale depends only on the mass ratio and on the slope of the spike, and not on the local density, total mass or on the orbital radius. We also describe the decay of dynamical friction as the environment is depleted, which presents a form common to all mass ratios. We identify an exponential regime, characterized by the depletion timescale, and a power-law regime which takes over once most of the particles whose orbits cross the path of the secondary have been removed. In this second regime the energy lost by the binary goes mainly to particles on orbits that do not cross that of the secondary. 

Our results hold at fixed radius, in a spike that is
initially unperturbed. For the detection of DM environments with GWs, we are interested in the last few years of the inspiral, where GW emission is large and the separation is not constant. At each radius, we must therefore take into account how previous phases of the inspiral have depleted the orbits that contribute to friction.
Indeed one important conclusion of our analysis is that the local density is not, in general, a good predictor of the energy loss, once depletion of the environment becomes significant. An accurate assessment of the dynamical friction force requires a detailed understanding of the evolution of the DM phase space and cannot be reduced to a function of the local DM density.

Based on the results presented here, we are currently developing phase-space Monte Carlo simulations of the binaries embedded in DM spikes (see e.g.~\cite{Kavanagh:2024lgq,Karydas:2026ctq} for preliminary descriptions), which allow us to follow the evolving energy and angular momentum of the spike. This Monte Carlo approach is fast and allows us to track the evolution of a binary through the inspiral.
Further steps towards the improvement of the dynamical friction prediction are the inclusion of relativistic effects in the binary dynamics and dynamical friction~\cite{Speeney:2022ryg,Vicente:2025gsg}, as well as the effects of accretion onto the primary BH. We leave these for future work.

\acknowledgments

The authors acknowledge funding from the \textit{Consolidaci\'on Investigadora} Project \textsc{DarkSpikesGW}, reference CNS2023-144071, financed by MCIN/AEI/10.13039/501100011033 and by the European Union ``NextGenerationEU”/PRTR. BJK also acknowledges the project \textsc{CosmoRadio} (PID2025-169666NB-I00) financed by MICIU/AEI/10.13039/501100011033 and by the FSE+. The Instituto de Física de Cantabria (IFCA) has been accredited as Unidad de Excelencia María de Maeztu, a distinction awarded by the Spanish State Research Agency for the period 01/06/2026 - 31/05/2030.

We acknowledge Santander Supercomputacion support group at the University of Cantabria who provided access to the supercomputer Altamira Supercomputer at the Institute of Physics of Cantabria (IFCA-CSIC), member of the Spanish Supercomputing Network, for performing simulations/analyses.

The authors thank Gianfranco Bertone, Theophanes Karydas and Rodrigo Vicente for productive discussions on this work. BJK also thanks Ippocratis Saltas and David Trestini for useful discussions on related work. 

\bibliography{main}

@article{Scarcella:2025dsh,
    author = "Scarcella, Francesca and Kavanagh, Bradley J.",
    title = "{Hints of dark matter spikes in low-mass x-ray binaries: A critical assessment}",
    eprint = "2510.11635",
    archivePrefix = "arXiv",
    primaryClass = "hep-ph",
    doi = "10.1103/6zcq-vtz9",
    journal = "Phys. Rev. D",
    volume = "113",
    number = "4",
    pages = "043043",
    year = "2026"
}

@misc{Sharpe:2026nqq,
    author = "Sharpe, Charlie and Ginat, Yonadav Barry and Spieksma, Thomas F. M. and Kocsis, Bence",
    title = "{The Depletion of Collisionless Dark Matter Spikes}",
    eprint = "2603.28866",
    archivePrefix = "arXiv",
    primaryClass = "gr-qc",
    year = "2026"
}

@article{Kavanagh:2024lgq,
    author = "Kavanagh, Bradley J. and Karydas, Theophanes K. and Bertone, Gianfranco and Di Cintio, Pierfrancesco and Pasquato, Mario",
    title = "{Sharpening the dark matter signature in gravitational waveforms. II. Numerical simulations}",
    eprint = "2402.13762",
    archivePrefix = "arXiv",
    primaryClass = "gr-qc",
    doi = "10.1103/PhysRevD.111.063071",
    journal = "Phys. Rev. D",
    volume = "111",  
    number = "6",
    pages = "063071",
    year = "2025"
}

@article{Hannuksela:2019vip,
    author = "Hannuksela, Otto A. and Ng, Kenny C. Y. and Li, Tjonnie G. F.",
    title = "{Extreme dark matter tests with extreme mass ratio inspirals}",
    eprint = "1906.11845",
    archivePrefix = "arXiv",
    primaryClass = "astro-ph.CO",
    doi = "10.1103/PhysRevD.102.103022",
    journal = "Phys. Rev. D",
    volume = "102",
    number = "10",
    pages = "103022",
    year = "2020"
}

@article{Caiozzo:2025mye,
    author = "Caiozzo, Roberto and Bertone, Gianfranco and Ullio, Piero and Vicente, Rodrigo and Kavanagh, Bradley J. and Gaggero, Daniele",
    title = "{Dark matter mounds from the collapse of supermassive stars: A general-relativistic analysis}",
    eprint = "2512.09985",
    archivePrefix = "arXiv",
    primaryClass = "gr-qc",
    doi = "10.1103/lnhp-tffg",
    journal = "Phys. Rev. D",
    volume = "113",
    number = "6",
    pages = "063052",
    year = "2026"
}

@misc{Karydas:2026ctq,
    author = "Karydas, Theophanes K. and Scarcella, Francesca and Kavanagh, Bradley J. and Bertone, Gianfranco",
    title = "{On the survival of dark matter spikes: Stellar and compact-object perturbations}",
    eprint = "2606.13761",
    archivePrefix = "arXiv",
    primaryClass = "astro-ph.GA",
    year = "2026"
}

@article{Green:2020jor,
    author = "Green, Anne M. and Kavanagh, Bradley J.",
    title = "{Primordial Black Holes as a dark matter candidate}",
    eprint = "2007.10722",
    archivePrefix = "arXiv",
    primaryClass = "astro-ph.CO",
    doi = "10.1088/1361-6471/abc534",
    journal = "J. Phys. G",
    volume = "48",
    number = "4",
    pages = "043001",
    year = "2021"
}

@article{Mack:2006gz,
    author = "Mack, Katherine J. and Ostriker, Jeremiah P. and Ricotti, Massimo",
    title = "{Growth of structure seeded by primordial black holes}",
    eprint = "astro-ph/0608642",
    archivePrefix = "arXiv",
    doi = "10.1086/518998",
    journal = "Astrophys. J.",
    volume = "665",
    pages = "1277--1287",
    year = "2007"
}

@article{Adamek:2019gns,
    author = "Adamek, Julian and Byrnes, Christian T. and Gosenca, Mateja and Hotchkiss, Shaun",
    title = "{WIMPs and stellar-mass primordial black holes are incompatible}",
    eprint = "1901.08528",
    archivePrefix = "arXiv",
    primaryClass = "astro-ph.CO",
    doi = "10.1103/PhysRevD.100.023506",
    journal = "Phys. Rev. D",
    volume = "100",
    number = "2",
    pages = "023506",
    year = "2019"
}

@misc{Tolino:2026zth,
    author = "Tolino, Agnese and Scarcella, Francesca and Kavanagh, Bradley J. and De Romeri, Valentina and Gaggero, Daniele",
    title = "{The swallowed spike: the formation of light primordial black hole structures around heavy seeds}",
    eprint = "2606.25031",
    archivePrefix = "arXiv",
    primaryClass = "astro-ph.CO",
    year = "2026"
}

@misc{HaloFeedback,
  author       = {Bradley J. Kavanagh},
  title        = {{HaloFeedback [Code, v0.9]}},
  month        = feb,
  year         = 2020,
  publisher    = {Zenodo},
  version      = {v0.9},
  doi          = {10.5281/zenodo.3688813},
  url          = {https://doi.org/10.5281/zenodo.3688813},
  howpublished = {\url{https://github.com/bradkav/HaloFeedback}, \href{https://doi.org/10.5281/zenodo.3688813}{DOI:10.5281/zenodo.3688813}}
}

@article{Lopez:2025eqz,
    author = "Lopez, Jaden and Profumo, Stefano",
    title = "{Suppression of indirect dark matter signals by a hidden companion}",
    eprint = "2511.13858",
    archivePrefix = "arXiv",
    primaryClass = "astro-ph.HE",
    doi = "10.1103/zqrw-sj9n",
    journal = "Phys. Rev. D",
    volume = "113",
    number = "6",
    pages = "063042",
    year = "2026"
}

@misc{Sharpe:2026kfk,
    author = "Sharpe, Charlie and Ginat, Yonadav Barry and Spieksma, Thomas F. M. and Heger, Alexander and Kocsis, Bence",
    title = "{The Irreversible Depletion of Dark Matter Spikes by Extreme-Mass-Ratio Inspirals}",
    eprint = "2609.37234",
    archivePrefix = "arXiv",
    primaryClass = "gr-qc",
    year = "2026"
}

@article{Chan:2022gqd,
    author = "Chan, Man Ho and Lee, Chak Man",
    title = "{Indirect Evidence for Dark Matter Density Spikes around Stellar-mass Black Holes}",
    eprint = "2212.05664",
    archivePrefix = "arXiv",
    primaryClass = "astro-ph.HE",
    doi = "10.3847/2041-8213/acaafa",
    journal = "Astrophys. J. Lett.",
    volume = "943",
    number = "2",
    pages = "L11",
    year = "2023"
}

@article{Chan:2024yht,
    author = "Chan, Man Ho and Lee, Chak Man",
    title = "{The First Robust Evidence Showing a Dark Matter Density Spike Around the Supermassive Black Hole in OJ 287}",
    eprint = "2402.03751",
    archivePrefix = "arXiv",
    primaryClass = "astro-ph.GA",
    doi = "10.3847/2041-8213/ad2465",
    journal = "Astrophys. J. Lett.",
    volume = "962",
    number = "2",
    pages = "L40",
    year = "2024"
}

@article{Kar:2023vqe,
    author = "Kar, Arpan and Kim, Hyomin and Kim, Sang Pyo and Scopel, Stefano",
    title = "{WIMP constraints from black hole low-mass X-ray binaries}",
    eprint = "2311.16539",
    archivePrefix = "arXiv",
    primaryClass = "hep-ph",
    reportNumber = "CQUeST-2023-0725",
    doi = "10.1088/1475-7516/2024/03/030",
    journal = "JCAP",
    volume = "03",
    pages = "030",
    year = "2024"
}

@article{Ireland:2024lye,
    author = "Ireland, Aurora",
    title = "{Dark spiky primordial black holes}",
    eprint = "2406.07624",
    archivePrefix = "arXiv",
    primaryClass = "astro-ph.CO",
    doi = "10.1103/PhysRevD.111.023513",
    journal = "Phys. Rev. D",
    volume = "111",
    number = "2",
    pages = "023513",
    year = "2025"
}

@article{Coogan:2021uqv,
    author = "Coogan, Adam and Bertone, Gianfranco and Gaggero, Daniele and Kavanagh, Bradley J. and Nichols, David A.",
    title = "{Measuring the dark matter environments of black hole binaries with gravitational waves}",
    eprint = "2108.04154",
    archivePrefix = "arXiv",
    primaryClass = "gr-qc",
    doi = "10.1103/PhysRevD.105.043009",
    journal = "Phys. Rev. D",
    volume = "105",
    number = "4",
    pages = "043009",
    year = "2022"
}

@article{Cole:2022ucw,
    author = "Cole, Philippa S. and Coogan, Adam and Kavanagh, Bradley J. and Bertone, Gianfranco",
    title = "{Measuring dark matter spikes around primordial black holes with Einstein Telescope and Cosmic Explorer}",
    eprint = "2207.07576",
    archivePrefix = "arXiv",
    primaryClass = "astro-ph.CO",
    doi = "10.1103/PhysRevD.107.083006",
    journal = "Phys. Rev. D",
    volume = "107",
    number = "8",
    pages = "083006",
    year = "2023"
}

@article{Bertone:2024wbn,
    author = "Bertone, Gianfranco and Wierda, A. Renske A. C. and Gaggero, Daniele and Kavanagh, Bradley J. and Volonteri, Marta and Yoshida, Naoki",
    title = "{Toward a realistic description of dark matter overdensities around black holes}",
    eprint = "2404.08731",
    archivePrefix = "arXiv",
    primaryClass = "astro-ph.CO",
    doi = "10.1103/5nnf-8fz9",
    journal = "Phys. Rev. D",
    volume = "112",
    number = "4",
    pages = "043537",
    year = "2025"
}

@article{Cole:2022yzw,
    author = "Cole, Philippa S. and Bertone, Gianfranco and Coogan, Adam and Gaggero, Daniele and Karydas, Theophanes and Kavanagh, Bradley J. and Spieksma, Thomas F. M. and Tomaselli, Giovanni Maria",
    title = "{Distinguishing environmental effects on binary black hole gravitational waveforms}",
    eprint = "2211.01362",
    archivePrefix = "arXiv",
    primaryClass = "gr-qc",
    doi = "10.1038/s41550-023-01990-2",
    journal = "Nature Astron.",
    volume = "7",
    number = "8",
    pages = "943--950",
    year = "2023"
}

@article{Planck:2018vyg,
    author = "Aghanim, N. and others",
    collaboration = "Planck",
    title = "{Planck 2018 results. VI. Cosmological parameters}",
    eprint = "1807.06209",
    archivePrefix = "arXiv",
    primaryClass = "astro-ph.CO",
    doi = "10.1051/0004-6361/201833910",
    journal = "Astron. Astrophys.",
    volume = "641",
    pages = "A6",
    year = "2020",
    note = "[Erratum: Astron.Astrophys. 652, C4 (2021)]"
}

@article{Vicente:2025gsg,
    author = "Vicente, Rodrigo and Karydas, Theophanes K. and Bertone, Gianfranco",
    title = "{A fully relativistic treatment of EMRIs in collisionless environments}",
    eprint = "2505.09715",
    archivePrefix = "arXiv",
    primaryClass = "gr-qc",
    doi = "10.1103/s4wh-x6c4",
    journal = "Phys. Rev. Lett.",
    volume = "135",
    number = "21",
    pages = "211401",
    year = "2025"
}

@inproceedings{Baryakhtar:2022hbu,
    author = "Baryakhtar, Masha and others",
    title = "{Dark Matter In Extreme Astrophysical Environments}",
    booktitle = "{Snowmass 2021}",
    eprint = "2203.07984",
    archivePrefix = "arXiv",
    primaryClass = "hep-ph",
    month = "3",
    year = "2022"
}

@article{Zhao:2005zr,
    author = "Zhao, Hong-Sheng and Silk, Joseph",
    title = "{Mini-dark halos with intermediate mass black holes}",
    eprint = "astro-ph/0501625",
    archivePrefix = "arXiv",
    doi = "10.1103/PhysRevLett.95.011301",
    journal = "Phys. Rev. Lett.",
    volume = "95",
    pages = "011301",
    year = "2005"
}

@article{Yue:2017iwc,
    author = "Yue, Xiao-Jun and Han, Wen-Biao",
    title = "{Gravitational waves with dark matter minispikes: the combined effect}",
    eprint = "1711.09706",
    archivePrefix = "arXiv",
    primaryClass = "gr-qc",
    doi = "10.1103/PhysRevD.97.064003",
    journal = "Phys. Rev. D",
    volume = "97",
    number = "6",
    pages = "064003",
    year = "2018"
}

@article{Barausse:2014pra,
    author = "Barausse, Enrico and Cardoso, Vitor and Pani, Paolo",
    editor = "Ciani, Giacomo and Conklin, John W. and Mueller, Guido",
    title = "{Environmental Effects for Gravitational-wave Astrophysics}",
    eprint = "1404.7140",
    archivePrefix = "arXiv",
    primaryClass = "astro-ph.CO",
    doi = "10.1088/1742-6596/610/1/012044",
    journal = "J. Phys. Conf. Ser.",
    volume = "610",
    number = "1",
    pages = "012044",
    year = "2015"
}

@article{Speeney:2022ryg,
    author = "Speeney, Nicholas and Antonelli, Andrea and Baibhav, Vishal and Berti, Emanuele",
    title = "{Impact of relativistic corrections on the detectability of dark-matter spikes with gravitational waves}",
    eprint = "2204.12508",
    archivePrefix = "arXiv",
    primaryClass = "gr-qc",
    doi = "10.1103/PhysRevD.106.044027",
    journal = "Phys. Rev. D",
    volume = "106",
    number = "4",
    pages = "044027",
    year = "2022"
}

@article{Montalvo:2024iwq,
    author = "Montalvo, Diego and Smith-Orlik, Adam and Rastgoo, Saeed and Sagunski, Laura and Becker, Niklas and Khan, Hazkeel",
    title = "{Post-Newtonian effects in compact binaries with a dark matter spike: A Lagrangian approach}",
    eprint = "2401.06084",
    archivePrefix = "arXiv",
    primaryClass = "gr-qc",
    doi = "10.3390/universe10110427",
    journal = "Universe",
    volume = "10",
    number = "11",
    pages = "427",
    year = "2024"
}

@book{Mikkola:2020lll,
    author = "Mikkola, Seppo",
    title = "{Gravitational Few-Body Dynamics}",
    doi = "10.1017/9781108868105",
    isbn = "978-1-108-86810-5, 978-1-108-49129-7",
    publisher = "Cambridge University Press",
    month = "4",
    year = "2020"
}

@article{Bozorgnia:2024pwk,
    author = "Bozorgnia, Nassim and Bramante, Joseph and Cline, James M. and Curtin, David and McKeen, David and Morrissey, David E. and Ritz, Adam and Viel, Simon and Vincent, Aaron C. and Zhang, Yue",
    title = "{Dark matter candidates and searches}",
    eprint = "2410.23454",
    archivePrefix = "arXiv",
    primaryClass = "hep-ph",
    doi = "10.1139/cjp-2024-0128",
    journal = "Can. J. Phys.",
    volume = "103",
    number = "8",
    pages = "671--703",
    year = "2025"
}

@misc{Xie:2026rpr,
    author = "Xie, Haoyi and Wang, Bo",
    title = "{Timing Error Calibration and Local Density Requirements for Dynamical Friction in Black Hole X-Ray Binaries}",
    eprint = "2612.09584",
    archivePrefix = "arXiv",
    primaryClass = "astro-ph.HE",
    month = "12",
    year = "2026"
}

@article{Holman:1998kq,
    author = "Holman, Matthew and Wiegert, Paul",
    title = "{Long term stability of planets in binary systems}",
    eprint = "astro-ph/9809315",
    archivePrefix = "arXiv",
    doi = "10.1086/300695",
    journal = "Astron. J.",
    volume = "117",
    pages = "621--628",
    year = "1999"
}

@article{Omelyan_2002,
   title={Optimized Forest–Ruth- and Suzuki-like algorithms for integration of motion in many-body systems},
   volume={146},
   ISSN={0010-4655},
   url={http://dx.doi.org/10.1016/S0010-4655(02)00451-4},
   DOI={10.1016/s0010-4655(02)00451-4},
   number={2},
   journal={Computer Physics Communications},
   publisher={Elsevier BV},
   author={Omelyan, I.P. and Mryglod, I.M. and Folk, R.},
   year={2002},
   month=jul, pages={188–202} }

@article{Springel:2005mi,
    author = "Springel, Volker",
    title = "{The Cosmological simulation code GADGET-2}",
    eprint = "astro-ph/0505010",
    archivePrefix = "arXiv",
    doi = "10.1111/j.1365-2966.2005.09655.x",
    journal = "Mon. Not. Roy. Astron. Soc.",
    volume = "364",
    pages = "1105--1134",
    year = "2005"
}

@article{Edwards:2019tzf,
    author = "Edwards, Thomas D. P. and Chianese, Marco and Kavanagh, Bradley J. and Nissanke, Samaya M. and Weniger, Christoph",
    title = "{Unique Multimessenger Signal of QCD Axion Dark Matter}",
    eprint = "1905.04686",
    archivePrefix = "arXiv",
    primaryClass = "hep-ph",
    doi = "10.1103/PhysRevLett.124.161101",
    journal = "Phys. Rev. Lett.",
    volume = "124",
    number = "16",
    pages = "161101",
    year = "2020"
}

@article{Yue_2019,
    author = "Yue, Xiao-Jun and Cao, Zhoujian",
    title = "{Dark matter minispike: A significant enhancement of eccentricity for intermediate-mass-ratio inspirals}",
    eprint = "1908.10241",
    archivePrefix = "arXiv",
    primaryClass = "astro-ph.HE",
    doi = "10.1103/PhysRevD.100.043013",
    journal = "Phys. Rev. D",
    volume = "100",
    number = "4",
    pages = "043013",
    year = "2019"
}

@article{Yue:2018vtk,
    author = "Yue, Xiao-Jun and Han, Wen-Biao and Chen, Xian",
    title = "{Dark matter: an efficient catalyst for intermediate-mass-ratio-inspiral events}",
    eprint = "1802.03739",
    archivePrefix = "arXiv",
    primaryClass = "gr-qc",
    doi = "10.3847/1538-4357/ab06f6",
    journal = "Astrophys. J.",
    volume = "874",
    number = "1",
    pages = "34",
    year = "2019"
}

@misc{Sharpe:2026tmp,
    author = "Sharpe, Charlie and Spieksma, Thomas F. M. and Ginat, Yonadav Barry and Beckmann, Ricarda S. and Heger, Alexander and Kocsis, Bence",
    title = "{Depletion of Dark Matter Spikes by Massive Black Hole Mergers}",
    eprint = "2611.13170",
    archivePrefix = "arXiv",
    primaryClass = "gr-qc",
    year = "2026"
}

@article{Eda:2013gg,
    author = "Eda, Kazunari and Itoh, Yousuke and Kuroyanagi, Sachiko and Silk, Joseph",
    title = "{New Probe of Dark-Matter Properties: Gravitational Waves from an Intermediate-Mass Black Hole Embedded in a Dark-Matter Minispike}",
    eprint = "1301.5971",
    archivePrefix = "arXiv",
    primaryClass = "gr-qc",
    doi = "10.1103/PhysRevLett.110.221101",
    journal = "Phys. Rev. Lett.",
    volume = "110",
    number = "22",
    pages = "221101",
    year = "2013"
}

@article{Barausse:2014tra,
    author = "Barausse, Enrico and Cardoso, Vitor and Pani, Paolo",
    title = "{Can environmental effects spoil precision gravitational-wave astrophysics?}",
    eprint = "1404.7149",
    archivePrefix = "arXiv",
    primaryClass = "gr-qc",
    doi = "10.1103/PhysRevD.89.104059",
    journal = "Phys. Rev. D",
    volume = "89",
    number = "10",
    pages = "104059",
    year = "2014"
}

@article{Macedo:2013qea,
    author = "Macedo, Caio F. B. and Pani, Paolo and Cardoso, Vitor and Crispino, Lu{\'\i}s C. B.",
    title = "{Into the lair: gravitational-wave signatures of dark matter}",
    eprint = "1302.2646",
    archivePrefix = "arXiv",
    primaryClass = "gr-qc",
    doi = "10.1088/0004-637X/774/1/48",
    journal = "Astrophys. J.",
    volume = "774",
    pages = "48",
    year = "2013"
}

@article{Zhang:2024ugv,
    author = "Zhang, Chao and Fu, Guoyang and Dai, Ning",
    title = "{Detecting dark matter halos with extreme mass-ratio inspirals}",
    eprint = "2401.04467",
    archivePrefix = "arXiv",
    primaryClass = "gr-qc",
    doi = "10.1088/1475-7516/2024/04/088",
    journal = "JCAP",
    volume = "04",
    pages = "088",
    year = "2024"
}

@article{Eroshenko:2016yve,
    author = "Eroshenko, Yu. N.",
    title = "{Dark matter density spikes around primordial black holes}",
    eprint = "1607.00612",
    archivePrefix = "arXiv",
    primaryClass = "astro-ph.HE",
    doi = "10.1134/S1063773716060013",
    journal = "Astron. Lett.",
    volume = "42",
    number = "6",
    pages = "347--356",
    year = "2016"
}

@article{Cardoso:2019rou,
    author = "Cardoso, Vitor and Maselli, Andrea",
    title = "{Constraints on the astrophysical environment of binaries with gravitational-wave observations}",
    eprint = "1909.05870",
    archivePrefix = "arXiv",
    primaryClass = "astro-ph.HE",
    doi = "10.1051/0004-6361/202037654",
    journal = "Astron. Astrophys.",
    volume = "644",
    pages = "A147",
    year = "2020"
}

@article{Eda:2014kra,
    author = "Eda, Kazunari and Itoh, Yousuke and Kuroyanagi, Sachiko and Silk, Joseph",
    title = "{Gravitational waves as a probe of dark matter minispikes}",
    eprint = "1408.3534",
    archivePrefix = "arXiv",
    primaryClass = "gr-qc",
    doi = "10.1103/PhysRevD.91.044045",
    journal = "Phys. Rev. D",
    volume = "91",
    number = "4",
    pages = "044045",
    year = "2015"
}

@article{Kavanagh:2020cfn,
    author = "Kavanagh, Bradley J. and Nichols, David A. and Bertone, Gianfranco and Gaggero, Daniele",
    title = "{Detecting dark matter around black holes with gravitational waves: Effects of dark-matter dynamics on the gravitational waveform}",
    eprint = "2002.12811",
    archivePrefix = "arXiv",
    primaryClass = "gr-qc",
    doi = "10.1103/PhysRevD.102.083006",
    journal = "Phys. Rev. D",
    volume = "102",
    number = "8",
    pages = "083006",
    year = "2020"
}

@article{Mukherjee:2023lzn,
    author = "Mukherjee, Diptajyoti and Holgado, A. Miguel and Ogiya, Go and Trac, Hy",
    title = "{Examining the effects of dark matter spikes on eccentric intermediate-mass ratio inspirals using N-body simulations}",
    eprint = "2312.02275",
    archivePrefix = "arXiv",
    primaryClass = "astro-ph.CO",
    doi = "10.1093/mnras/stae1989",
    journal = "Mon. Not. Roy. Astron. Soc.",
    volume = "533",
    number = "2",
    pages = "2335--2355",
    year = "2024"
}

@article{Karydas:2024fcn,
    author = "Karydas, Theophanes K. and Kavanagh, Bradley J. and Bertone, Gianfranco",
    title = "{Sharpening the dark matter signature in gravitational waveforms.~I.~Accretion and eccentricity evolution}",
    eprint = "2402.13053",
    archivePrefix = "arXiv",
    primaryClass = "gr-qc",
    doi = "10.1103/PhysRevD.111.063070",
    journal = "Phys. Rev. D",
    volume = "111",
    number = "6",
    pages = "063070",
    year = "2025"
}

@article{Bertone:2018krk,
    author = "Bertone, Gianfranco and Tait, Tim M. P.",
    title = "{A new era in the search for dark matter}",
    eprint = "1810.01668",
    archivePrefix = "arXiv",
    primaryClass = "astro-ph.CO",
    doi = "10.1038/s41586-018-0542-z",
    journal = "Nature",
    volume = "562",
    number = "7725",
    pages = "51--56",
    year = "2018"
}

@article{Ullio:2001fb,
    author = "Ullio, Piero and Zhao, HongSheng and Kamionkowski, Marc",
    title = "{A Dark matter spike at the galactic center?}",
    eprint = "astro-ph/0101481",
    archivePrefix = "arXiv",
    doi = "10.1103/PhysRevD.64.043504",
    journal = "Phys. Rev. D",
    volume = "64",
    pages = "043504",
    year = "2001"
}

@article{Gondolo:1999ef,
    author = "Gondolo, Paolo and Silk, Joseph",
    title = "{Dark matter annihilation at the galactic center}",
    eprint = "astro-ph/9906391",
    archivePrefix = "arXiv",
    reportNumber = "MPI-PHT-99-10, OUAST-99-9",
    doi = "10.1103/PhysRevLett.83.1719",
    journal = "Phys. Rev. Lett.",
    volume = "83",
    pages = "1719--1722",
    year = "1999"
}

@article{Bertone:2004pz,
    author = "Bertone, Gianfranco and Hooper, Dan and Silk, Joseph",
    title = "{Particle dark matter: Evidence, candidates and constraints}",
    eprint = "hep-ph/0404175",
    archivePrefix = "arXiv",
    reportNumber = "FERMILAB-PUB-04-047-A",
    doi = "10.1016/j.physrep.2004.08.031",
    journal = "Phys. Rept.",
    volume = "405",
    pages = "279--390",
    year = "2005"
}

@ARTICLE{Chandrasekhar:1943I,
       author = {{Chandrasekhar}, S.},
        title = "{Dynamical Friction. I. General Considerations: the Coefficient of Dynamical Friction.}",
      journal = {Astrophys. J.},
         year = 1943,
        month = mar,
       volume = {97},
        pages = {255},
          doi = {10.1086/144517},
       adsurl = {https://ui.adsabs.harvard.edu/abs/1943ApJ....97..255C}
}

@ARTICLE{Chandrasekhar:1943II,
       author = {{Chandrasekhar}, S.},
        title = "{Dynamical Friction. II. The Rate of Escape of Stars from Clusters and the Evidence for the Operation of Dynamical Friction.}",
      journal = {Astrophys. J.},
         year = 1943,
        month = mar,
       volume = {97},
        pages = {263},
          doi = {10.1086/144518},
       adsurl = {https://ui.adsabs.harvard.edu/abs/1943ApJ....97..263C}
}

@ARTICLE{Chandrasekhar:1943III,
       author = {{Chandrasekhar}, S.},
        title = "{Dynamical Friction. III. a More Exact Theory of the Rate of Escape of Stars from Clusters.}",
      journal = {Astrophys. J.},
         year = 1943,
        month = jul,
       volume = {98},
        pages = {54},
          doi = {10.1086/144544},
       adsurl = {https://ui.adsabs.harvard.edu/abs/1943ApJ....98...54C}
}

@misc{NbodyIMRI,
  author       = {Bradley J. Kavanagh},
  title        = {{NbodyIMRI [Code, v1.1]}},
  month        = jan,
  year         = 2026,
  publisher    = {Zenodo},
  version      = {v1.1},
   doi          = {10.5281/zenodo.18380090},
  url          = {https://doi.org/10.5281/zenodo.10641173},
  howpublished={\url{https://github.com/bradkav/NbodyIMRI}, \href{https://doi.org/10.5281/zenodo.10641173}{DOI:10.5281/zenodo.10641173}}
}

@misc{Herrera:2026wcj,
  author = {Herrera, Gonzalo and others},
  title = {{Active Galactic Nuclei as Beyond the Standard Model Laboratories: a White Paper}},
  eprint = {2611.21736},
  archiveprefix = {arXiv},
  primaryclass = {hep-ph},
  reportnumber = {FERMILAB-PUB-26-0822-T},
  year = {2026},
}

@book{BinneyTremaine2008,
  author = {Binney, James and Tremaine, Scott},
  title = {Galactic Dynamics},
  edition = {2},
  publisher = {Princeton University Press},
  address = {Princeton, NJ},
  year = {2008},
  isbn = {978-0-691-13026-2},
}

@article{LISA:2022yao,
  author = {Seoane, Pau Amaro and others},
  collaboration = {LISA},
  title = {{Astrophysics with the Laser Interferometer Space Antenna}},
  eprint = {2203.06016},
  archiveprefix = {arXiv},
  primaryclass = {gr-qc},
  doi = {10.1007/s41114-022-00041-y},
  journal = {Living Rev. Rel.},
  volume = {26},
  number = {1},
  pages = {2},
  year = {2023},
}

@article{Wisdom1980,
  author  = {Wisdom, Jack},
  title   = {The resonance overlap criterion and the onset of stochastic
             behavior in the restricted three-body problem},
  journal = {Astron. J.},
  volume  = {85},
  pages   = {1122--1133},
  year    = {1980},
  doi     = {10.1086/112778}
}

@article{TremaineWeinberg1984,
  author  = {Tremaine, Scott and Weinberg, Martin D.},
  title   = {Dynamical friction in spherical systems},
  journal = {Mon. Not. R. Astron. Soc.},
  volume  = {209},
  pages   = {729--757},
  year    = {1984},
  doi     = {10.1093/mnras/209.4.729}
}

@article{Eggleton1983,
  author  = {Eggleton, Peter P.},
  title   = {Approximations to the radii of {R}oche lobes},
  journal = {Astrophys. J.},
  volume  = {268},
  pages   = {368--369},
  year    = {1983},
  doi     = {10.1086/160960}
}

@article{Becker:2021ivq,
    author = "Becker, Niklas and Sagunski, Laura and Prinz, Lukas and Rastgoo, Saeed",
    title = "{Circularization versus eccentrification in intermediate mass ratio inspirals inside dark matter spikes}",
    eprint = "2112.09586",
    archivePrefix = "arXiv",
    primaryClass = "gr-qc",
    doi = "10.1103/PhysRevD.105.063029",
    journal = "Phys. Rev. D",
    volume = "105",
    number = "6",
    pages = "063029",
    year = "2022"
}

@article{Dai:2021olt,
    author = "Dai, Ning and Gong, Yungui and Jiang, Tong and Liang, Dicong",
    title = "{Intermediate mass-ratio inspirals with dark matter minispikes}",
    eprint = "2111.13514",
    archivePrefix = "arXiv",
    primaryClass = "gr-qc",
    doi = "10.1103/PhysRevD.106.064003",
    journal = "Phys. Rev. D",
    volume = "106",
    number = "6",
    pages = "064003",
    year = "2022"
}

@article{Dosopoulou:2023umg,
    author = "Dosopoulou, Fani",
    title = "{Dynamical friction in dark matter spikes: Corrections to Chandrasekhar{\textquoteright}s formula}",
    eprint = "2305.17281",
    archivePrefix = "arXiv",
    primaryClass = "astro-ph.HE",
    doi = "10.1103/PhysRevD.110.083027",
    journal = "Phys. Rev. D",
    volume = "110",
    number = "8",
    pages = "083027",
    year = "2024"
}

@article{Mitra:2025tag,
    author = "Mitra, Soumodeep and Speeney, Nicholas and Chakraborty, Sumanta and Berti, Emanuele",
    title = "{Extreme mass ratio inspirals in rotating dark matter spikes}",
    eprint = "2505.04697",
    archivePrefix = "arXiv",
    primaryClass = "gr-qc",
    doi = "10.1103/ycl1-kx7d",
    journal = "Phys. Rev. D",
    volume = "112",
    number = "4",
    pages = "044030",
    year = "2025"
}

@article{Karydas:2025bkj,
    author = "Karydas, Theophanes K. and Vicente, Rodrigo and Bertone, Gianfranco",
    title = "{Mass and spin coevolution of black holes inspiralling through dark matter}",
    eprint = "2510.13604",
    archivePrefix = "arXiv",
    primaryClass = "gr-qc",
    doi = "10.1103/grjg-5k5w",
    journal = "Phys. Rev. D",
    volume = "113",
    number = "4",
    pages = "043057",
    year = "2026"
}

\appendix
\crefalias{section}{appendix}
\crefalias{subsection}{appendix}

\section{Multi-level timestep integrator}
\label{sec:timesteps}

The simulations performed here use an updated version of the \NbodyIMRI code~\cite{NbodyIMRI,Kavanagh:2024lgq,Scarcella:2025dsh}. This version uses a two-level timestep, with most particles on the same global timestep $\Delta t$ (``outer" particles) and those particles closest to the binary (``inner" particles) on a shorter timestep $\Delta t_\mathrm{sub} = \Delta t/n$, for some integer $n$. In practice, we fix $n = 10$ substeps per main timestep. 

The partition between inner and outer particles occurs at a distance $r_\mathrm{partition}$ from the heavier mass $m_1$. We fix the partition radius to $r_\mathrm{partition} = a + r_\mathrm{Hill}$, where $a$ is the radius of the circular binary and $r_\mathrm{Hill} = a \left[m_2/(3m_1)\right]^{1/3}$ is the Hill radius (within which the gravitational influence of the secondary is expected to dominate). Particles are considered to be on the short timestep $\Delta t_\mathrm{sub}$ if they are either within the inner region at the start of the long timestep $\Delta t$ or would cross into the inner region by the end of the long timestep. With this partition, typically around $10\%$ of the DM particles are evolving on the short timestep at any one time. 

The timestepping is achieved by ``subcycling" the short timesteps in between long steps (see e.g.~\cite{Mikkola:2020lll,Springel:2005mi} for a discussion). That is, the evolution of the system over one timestep $U(\Delta t)$ consists of the following operations:
\begin{align}
\label{eq:substeps}
\begin{split}
      &K_\mathrm{out}\left(\frac{\Delta t}{2}\right) \left[D_\mathrm{out}\left(
      \frac{\Delta t}{n}\right)U_\mathrm{in}\left(
      \frac{\Delta t}{n}\right)\right]^n K_\mathrm{out}\left(\frac{\Delta t}{2}\right)\\
      &=K_\mathrm{out}\left(\frac{\Delta t}{2}\right) D_\mathrm{out}(\Delta t)\left[U_\mathrm{in}\left(
      \frac{\Delta t}{n}\right)\right]^n K_\mathrm{out}\left(\frac{\Delta t}{2}\right)\,.  
\end{split}
\end{align}
Here, $K_\mathrm{out}$ corresponds to a kick (force calculation and velocity update) for the outer particles. This kick also updates the velocity of the secondary using the corresponding force from the outer particles. $D_\mathrm{out}$ corresponds to a drift (position update) of the outer particles. $U_\mathrm{in}$ corresponds to a full evolution of the BHs and the inner particles on the shorter timestep, including the BH-BH and BH-inner particle forces. In practice, for these inner steps we use the 4th order PEFRL step~\cite{Omelyan_2002}. This procedure amounts to using a 2nd order kick-drift-kick step to evolve the outer particles, with the drift step replaced by $n$ full 4th order sub-steps, drifting the outer particles also on the shorter timestep. The second line of \cref{eq:substeps} follows because the outer particles do not receive any kicks during the inner sub-steps, meaning that the $n$ kicks can be collected together and applied at once.

\section{Measurements from the energy curves}
\label{app:data_analysis}

\subsection*{Energy curves}

For each $m_2$ the energy $E(t)$ is the mean over the
realizations. We replace the first ten orbits of the main runs (one measurement per orbit, $10^4$ particles) with readings from the HR runs (20 measurements per orbit, $10^6$ particles ). The main run is shifted by a constant, so that $E(t)$ is continuous at the seam.

\subsection*{Initial decay rate}
The initial energy loss rate $\dot E_0$ is estimated as the slope of a straight line through the origin, $\Delta E=\dot E_0\,t$. We fit by least squares to the HR curve, over a window covering the linear portion of the curve. The window is chosen by eye. It includes the first 9 orbits for the lightest secondaries and shrinks to 1 orbit for $m_2\geq2.2\,M_\odot$. To estimate the uncertainty on $\dot E_0$ we combine in quadrature: the statistical error, estimated as the standard error of the mean of the slopes fitted to the individual realizations; a systematic part which accounts for the choice of the fitting window. For the latter, we repeat the fit with the upper edge of the window halved and doubled, and take half the difference between the upper and lower values. The second term dominates for the heaviest secondaries.

\subsection*{Energy loss rate as a function of time}
The rate $\dot E(t)$ is obtained as follows. We define a grid of logarithmically spaced times; a window centered at each point, with adaptive size, selects a number of $E(t)$ data points. A linear fit through these points then gives the value of $\dot E (t)$. The window selects only 4 points in the initial phase, where the variation is fast, and we increase it at late times where shot noise is large. The grid stops at 10k orbits to avoid bias from mis-centering of the window.

\subsection*{Depletion rate: first estimate}
For an exponentially decaying rate we have 
\begin{equation}
    \frac{\Delta E}{\dot E_0 \,  t}=\frac{1-e^{-\kappa t}}{ \kappa t} \,.
\end{equation} 
We obtain a first estimate $\kappa_\times$ of the depletion rate finding the time $t_2$ at which the measured ratio $\Delta E/(\dot E_0  t_2)$ crosses $(1-e^{-2})/2\simeq0.43$ and take $\kappa_\times=2/t_2$. The measurement is more accurate for heavier secondaries, where the exponential knee is resolved. We find that it is degenerate with the value of $\dot E_0$, especially at small masses. We use $\kappa_\times$ to calibrate the measurement of $\kappa$ through the rescaling of the energy curves (below).

\subsection*{Curve superposition}
The energy loss curves $\Delta E (t)$ can be superposed onto each other through the transformation
\begin{equation}
 x \equiv  \kappa\,t , \qquad y \equiv \frac{\kappa\,\Delta E}{\dot E_{0} } .
  \label{eq:xy}
\end{equation}
We perform a first rescaling of each curve using the measured $\dot E_0$ and the first estimate of the depletion rate $\kappa_\times$. Then, we improve the superposition varying $\kappa$ and $\dot E_0$ to find the values that minimize the distance between the curves. We use as reference the heaviest secondary, and proceed recursively: each new curve is rescaled vertically and horizontally to minimize the mean squared difference from the median of the curves rescaled so far. To allow the comparison, each curve is interpolated linearly in
$(\ln x,\ln y)$ onto a common grid of 1000 points uniform in $\ln x$ (the energy is measured once per orbit; the orbital period, hence the original time sampling, depends on $m_2$). The rescaled curves are shown in the left panel of \cref{fig:registered}. The pairs of values $(\kappa, \dot E_0)$ are then also used to rescale the $\dot E (t)$ curves, shown superposed in the right panel of \cref{fig:registered}. The values of $\dot E_0$ that minimize the difference are below the ones we measure from the initial decay of the binary by up to $30 \%$. This shows up in \cref{fig:registered}, where the measured curves lie above the exponential model for $x \lesssim 10^{-1}$.

\subsection*{Depletion rate measurement} The values of $\kappa$ obtained through the rescaling of the $\Delta E$ curves are the measurements we report for the depletion rate (\cref{fig:kappa}). They agree to within a factor 2 with the estimate $\kappa_\times$; using the full shape of the curve allows us to obtain a measurement that does not depend on the measurements of $\dot E_0$ or on the assumption of an exponential decay. The overall normalization of $\kappa$ still carries those dependencies, as it is set by the value of $\kappa_\times$ for the reference curve.

\section{Binding energy of the crossing orbits}
\label{sec:app:binding}

Here, we compute the total binding energy stored by the DM particles whose orbits cross that of the secondary from their phase-space distribution $f$. We assume an isotropic distribution function centered on the primary $m_1$, which is taken at rest, and a circular orbit for the secondary (all assumptions valid in the limit $q \rightarrow 0$).

An orbit of semi-major axis $a$ and eccentricity $e$ spans $r\in[a(1-e),a(1+e)]$, so it crosses a circular orbit of radius $r_0$ iff $2a>r_0$ and
$e> e_{\min}\equiv |1-r_0/a| $. The binding energy in crossing orbits is given by
\begin{equation}
  E_{\rm cross}(r_0)=\int_{r_0/2}^{\infty}\!da\int_{e_{\min}(r_0)}^{1}\!de\;\mathcal M(a,e)\,\frac{Gm_1}{2a} \, ,
  \label{eq:Ecross_ae}
\end{equation}
where $\mathcal M(a,e)$ is the differential mass of the particles in the orbital parameters $a, e$ . Given a phase-space density $f(\mathcal{E}, L) $, we first integrate it to obtain the differential mass in $\mathcal{E}, L$
\begin{align}
      &\mathcal M(\mathcal{E},L)=\!\int\!\!d^3x\,d^3v\,\delta(\mathcal{E}{+}H)\,\delta(L{-}|\mathbf x{\times}\mathbf v|)\, 
    f({-}H,|\mathbf x{\times}\mathbf v|) \nonumber\\
  &=8\pi^2\!\!\int\!\!r^2dr\!\!\int\!\!v_t\,dv_t\,dv_r\;\delta(\mathcal{E}+H)\,\delta(L-rv_t)\,f(-H, rv_t)\nonumber\\  &=(4\pi)^2L\,f(\mathcal{E},L)\int_{r_{\rm p}}^{r_{\rm a}}dr \left[2(\psi -\mathcal{E}) -L^2/r^2\right]^{-\frac{1}{2}}\,,\nonumber\\
  &=8\pi^2\,L\,T_\mathrm{r}(\mathcal{E},L) \,f(\mathcal{E},L)\, 
\label{eq:MepsL}
\end{align}
where $H=\mathbf{v}^2/2- \psi$ is the energy per unit mass, $- \psi$ is the potential energy per unit mass and $T_\mathrm{r}$ is the radial period of the orbit.

In a Kepler potential $T_\mathrm{r}=T_\mathrm{orb}=2 \pi \sqrt{a^3/G m_1}$; the phase-space density of an isotropic distribution is also a function of the energy only, $f= f(\mathcal{E})$. Changing variables to $a, e$ we find
\begin{equation}
    \mathcal M(a,e) = 8 \pi^3 f \left(\frac{Gm_1}{2a}\right) \, (G m_1)^\frac{3}{2} \, e \, a^\frac{1}{2} \, .
    \label{eq:Mae}
\end{equation}
For a power-law profile, $f(\mathcal{E})$ is given by~\cite{Edwards:2019tzf}
\begin{equation}
  f(\mathcal{E})=\frac{\rho_0}{(2\pi)^{3/2}}\,\frac{\Gamma(\gamma+1)}{\Gamma(\gamma-\tfrac12)} \Big(\frac{Gm_1}{r_0}\Big)^{-\gamma}\mathcal{E}^{\gamma-3/2} \, ,
  \label{eq:fA}
\end{equation}
where $\rho_0$ is the density at $r_0$. 

The integrand of \cref{eq:Ecross_ae} is then linear in the eccentricity; we perform the integration finding
\begin{equation}
    \int_{|1-r_0/a|}^{1} de \,  e = \frac{1}{2} \left( \frac{2r_0}{a} - \frac{r_0^2}{a^2}\right) \,. 
    \label{eq:Ecrossde}
\end{equation}
With \cref{eq:Mae} and \cref{eq:fA}, the integral of \cref{eq:Ecross_ae} over the semi-major axis becomes
\begin{equation}
  \int_{r_0/2}^{\infty}\!a^{1-\gamma}\Big(\frac{2r_0}{a}-\frac{r_0^2}{a^2}\Big) \, da =\frac{2^{\gamma} \, r_0^{2-\gamma}}{\gamma(\gamma-1)} ,
  \label{eq:Ecrossda}
\end{equation}
convergent for $\gamma >1$.
Finally, we obtain 
\begin{equation}
    E_{\rm cross}(r_0)=  4\pi^{3/2}\,\frac{\Gamma(\gamma-1)}{\Gamma(\gamma-\tfrac12)}\;\rho_0\,r_0^3\,\frac{Gm_1}{2r_0} \,. 
\end{equation}
The integral is performed over all crossing orbits. However, we expect the wider orbits to cross at higher speed and less frequently, and therefore couple less to the secondary. At the same time, the outer orbits carry mass but little binding energy. 
Their contribution can be quantified by restricting the integral of Eq.~(\ref{eq:Ecrossda}) to $a > a_{\max}$. The fraction of the binding energy stored in orbits of
semi-major axis larger than $a_{\max}$ is
\begin{equation}
\frac{E_{\rm cross}(a > a_{\max})}{E_{\rm cross}}
  = \gamma\, x_{\max}^{\gamma-1} - (\gamma-1)\, x_{\max}^{\gamma} \,, 
\label{eq:Ecross_share}
\end{equation}
where $x_{\rm max}\equiv r_0/2a_{\rm max}$. For $\gamma>1$ this fraction
decreases as $a_{\rm max}^{1-\gamma}$, so the result is insensitive to the
upper cutoff as long as the profile is steep, as is the case for DM spikes. The convergence is slower for shallower profiles, and application to shallow cusps would require choosing $a_{\rm max}$ to select the relevant orbits. 

\section{DM orbit classification}
\label{sec:app:classes}

\begin{figure}[t]
    \centering    
    \includegraphics[width=.9\linewidth]{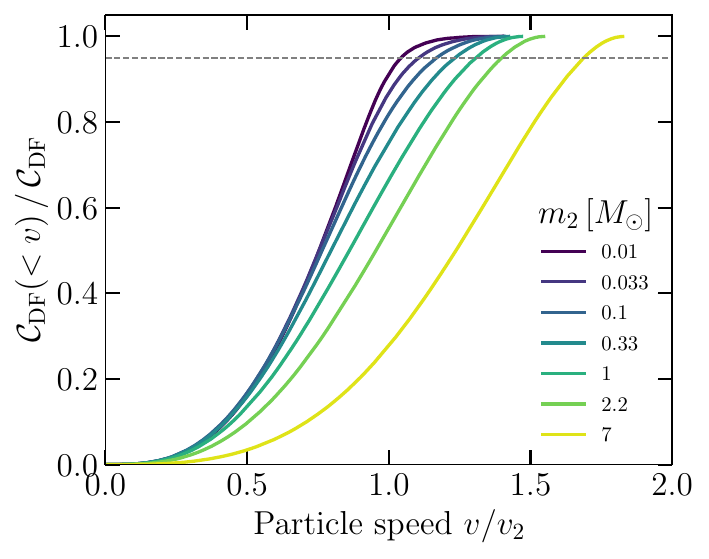}
    \caption{\textbf{Speed cut for the slow crossing orbits.} Fraction of the dynamical friction coefficient $\mathcal{C}_{\rm DF}$ contributed by particles slower than $v$, as a function of $v$ in units of the speed $v_2$ of the secondary, for several values of $m_2$. The dotted line marks $95\%$ of the total; the speed at which each curve crosses it defines $v_{\rm max}(m_2)$.}
    \label{fig:vcut}
\end{figure}

Orbits are classified and labeled at the start of each run. The particle states contain the position $\mathbf x_{m_1}$ and velocity $\mathbf v_{m_1}$ of every particle relative to $m_1$. Each particle is assigned the Kepler orbit it would follow about $m_1$ alone, as follows. We compute the energy and angular momentum
\begin{equation}
  \mathcal{E}=\frac{G\, m_1}{r}-\tfrac12u^2,\qquad L=|\mathbf x\times\mathbf u| , \, 
  \label{eq:class_epsL}
\end{equation}
where the  positions $r=|\mathbf x|$ and velocities $\mathbf u$ are chosen to match the initialization procedure. The spike is initialized centered around $m_1$, and velocities are obtained through the Eddington inversion procedure neglecting the initial orbital velocity of $m_1$. Therefore, we take $\mathbf x$ to be the initial position relative to $m_1$ and $\mathbf u$ to be the velocity in the center of mass frame:
\begin{equation}
  \mathbf{u}=\mathbf{v}_{m_1}-\frac{q}{1+q}\,\mathbf{v}_{2,m_1}\,,
\end{equation}
where $\mathbf{v}_{m_1}$ and $\mathbf{v}_{2,m_1}$ are the velocities of the particle and of the secondary relative to $m_1$.
At low $q$ the definition of the velocity is unambiguous since the orbital speed of $m_1$ is negligible; at high $q$, orbits are not perturbations of Keplerian ones, so a correct definition does not exist. For $\mathcal{E}>0$ we get the semi-major axis, eccentricity and turning points 
\begin{equation}
\begin{split}
  a&=\frac{G\, m_1}{2\mathcal{E}},\qquad e=\sqrt{1-\frac{2\mathcal{E} L^2}{(G \, m_1)^2}},\\
  r_{\rm peri}&=a(1-e),\qquad r_{\rm apo}=a(1+e).
\end{split}
  \label{eq:class_elements}
\end{equation}
Particles with $\mathcal{E}\le0$ are labeled as unbound.
The bound particles are divided in three classes, depending on whether or not their orbits cross the path of the secondary at $r_0$:
\begin{equation}
\begin{aligned}
  &\text{inner:}    && r_{\rm apo}<r_0,\\
  &\text{crossing:} && r_{\rm peri}<r_0<r_{\rm apo},\\
  &\text{outer:}    && r_{\rm peri}>r_0 \, .
\end{aligned}
  \label{eq:class_crossing}
\end{equation}
We further classify orbits based on their velocity at $r_0$, inferred from their Kepler orbit. In the velocity independent Chandrasekhar picture, only particles which travel at velocity lower than the secondary contribute to the friction. When including the velocity dependence in the integral, as in \cref{eq:DF_coefficient} this is no longer true. We compute numerically the cumulative contribution to $\mathcal{C}_{\rm DF}$ over the velocity distribution and define $v_\mathrm{max} (m_2)$ as the cut that corresponds to the $95$th percentile. The cut is illustrated in Fig.~\ref{fig:vcut}. Crossing orbits whose speed at $r_0$ is below $v_{\rm max}$ are labeled as slow, the others as fast.

\section{Measuring the spike density}
\label{app:density}

\begin{figure}[t]
    \centering  \includegraphics[width=0.9\linewidth]{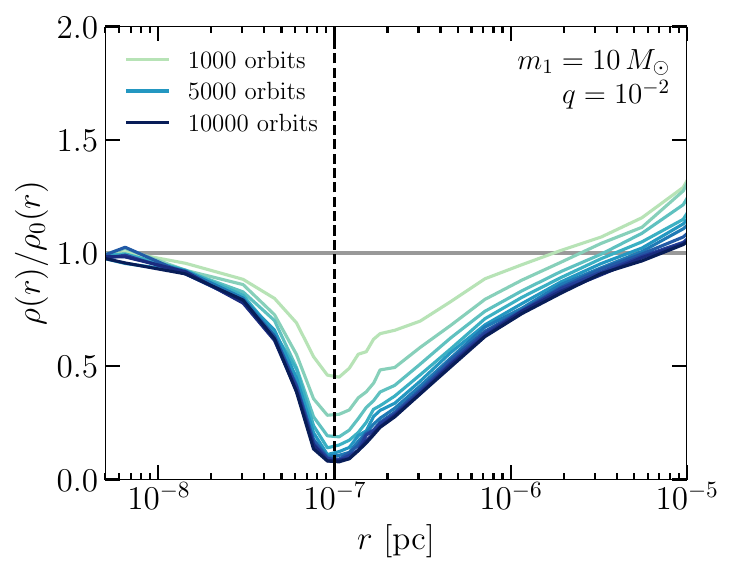}
    \caption{\textbf{Depletion profiles.} Evolution of density in the vicinity of the orbital radius (indicated by the vertical line). The profiles are averages across the 32 realizations of the binary system with $m_1 =10 \, \Msun$ and $m_2 = 0.1 \, \Msun$. }
    \label{fig:profiles}
\end{figure}

At each snapshot of the simulation the particles are binned in radius about the center of mass and we save the corresponding profile. The evolution of the density profile for $q=0.01$, averaged over realizations, is shown in \cref{fig:profiles}.
To measure the density $\rho(r_0)$ along the path of $m_2$, we select the two bins which cover the shell $0.85\,r_0<r<1.15\,r_0$. We estimate $\rho(r_0)$ as the total particle mass in the shell divided by its volume, averaged over the realizations and normalized to its initial value. Two populations are excluded from the count: 
\begin{enumerate}
    \item Particles found within the Hill radius of $m_2$, with negative energy relative to it, in at least three consecutive snapshots. These are binned separately and subtracted.
    \item For $q \geq 0.33$, as $m_1$ orbits the center of mass some of the particles it carries along with it enter the spherical shell around the orbit of $m_2$. We remove them with a condition on the distance to $m_1$, requiring it to be larger than the Roche-lobe radius of $m_1$~\cite{Eggleton1983}.
\end{enumerate}
The curves of Fig.~7 are averaged in logarithmically spaced time bins to reduce shot noise.

\end{document}